%% file: main.tex
\documentclass[manuscript,screen,nonacm]{acmart}
\usepackage{tabularx}
\setcitestyle{numbers,sort&compress}
\setcopyright{none}
\begin{document}

\title{Guarantees and Assumptions in Data-Driven Cyber-Physical Systems: A Survey}
\titlenote{This work is supported by the National Science Foundation under the NSF CAREER Award CNS-2440920. Any opinions, findings, conclusions, and recommendations expressed in this material are those of the authors and do not necessarily reflect the views of the National Science Foundation or the U.S. Government.}

\author{Chengyu Li}
\affiliation{%
  \department{Department of ECE}
  \institution{University of Florida}
  \city{Gainesville}
  \state{Florida}
  \country{USA}}
\email{lichengyu@ufl.edu}

\author{Saleh Faghfoorian}
\affiliation{%
  \department{Department of ECE}
  \institution{University of Florida}
  \city{Gainesville}
  \state{Florida}
  \country{USA}}
\email{faghfoorian.m@ufl.edu}

\author{Ivan Ruchkin}
\affiliation{%
  \department{Department of ECE}
  \institution{University of Florida}
  \city{Gainesville}
  \state{Florida}
  \country{USA}}
\email{iruchkin@ece.ufl.edu}

\renewcommand{\shortauthors}{Li et al.}

\begin{abstract}
\input{sections/0_abstract}
\end{abstract}
\maketitle

\input{sections/1_introduction}
\input{sections/2_scope-and-definitions}
\input{sections/3_survey-methodology}

\input{sections/4_guarantees}
\input{sections/5_assumptions}
\input{sections/6_comparison}
\input{sections/7_representation-requirements}
\input{sections/8_discussion}
\input{sections/9_conclusion}

\input{main.bbl}

\end{document}

%% file: sections/0_abstract.tex
Data-driven cyber-physical systems combine physical processes with learned components or uncertainty bounds in a closed loop. In these systems, rigorous guarantees for properties such as safety and stability are established under assumptions on the system, data, and environment by methods across many areas, including control, machine learning, and formal methods. However, prior surveys do not systematically trace how assumptions are used to establish each guarantee. From 3,382 randomized Scopus records (2016–2025), the first 60 eligible publications yield 356 guarantees and 1,072 assumptions. This survey develops multidimensional taxonomies, traces dependencies, evaluates languages for formalizing assumptions, and outlines four open challenges.

%% file: sections/1_introduction.tex
\section{Introduction}
\label{sec:introduction}

Data-driven cyber-physical systems (CPS), such as autonomous vehicles and power grids, combine physical processes with learned models to operate in uncertain environments~\cite{brunkeSafeLearningRobotics2022}. Typically used for perception and control, these models interact with the physical process in a closed loop, where each control action affects future states and state distributions~\cite{leeCyberPhysicalSystems2008,rossReductionImitationLearning2011}. Since small prediction or control errors can compound over time in this loop, a guarantee on an individual component may not guarantee desired closed-loop behavior~\cite{seshiaFormalSpecificationDeep2018}. Simulation and physical tests also cover only a finite number of trajectories~\cite{koopmanChallengesAutonomousVehicle2016}. To establish rigorous \emph{guarantees} $G$ for properties such as safety, stability, or optimality, engineers rely on proofs with \emph{assumptions} $A$ about the system model, data, and operating environment~\cite{fisacGeneralSafetyFramework2019,seshiaVerifiedArtificialIntelligence2022}. However, a proof establishes only an implication ($A \Rightarrow G$): even when the proof is mathematically sound, the system can fail in deployment if an assumption on the model, data, or environment is violated~\cite{rushbySoftwareVerificationSystem2009,jhaModelCenteredAssuranceAutonomous2020,koopmanHowSafeSafe2022}.

The exact assumptions of a guarantee depend on the specific argument that establishes it. We refer to that argument as a \emph{support} $S$, which can be a proof, certificate, verification procedure, or runtime mechanism. In a research publication, a support tends to combine conditions from the system model, component equations, intermediate lemmas, and theorem statements --- regardless of whether they are labeled ``Assumptions.'' Even when two guarantees establish the same property (e.g., deterministic safety for all future times), their supports can require quite different conditions on the system, the learned component, and the data. For instance, in approximate model predictive control (MPC), an invariance proof establishes constraint satisfaction at all time steps by projecting a neural network's outputs onto admissible inputs that keep the next state in a robust control invariant set~\cite{paulsonApproximateClosedLoopRobust2020}. That support relies on four assumptions: linear dynamics with disturbances, set invariance, a feasible projection, and an initial state in the invariant set, without any bound on the neural network's approximation error. An alternative for guaranteeing safety is controller transfer, in which a synthesis algorithm maps a source controller through a learned inverse-dynamics model, and a barrier-certificate argument assures the resulting closed-loop system~\cite{nadaliTransferSafetyControllers2024}. This support depends directly on nine assumptions and indirectly on three more through an earlier bound on the transition error. These twelve assumptions include known Lipschitz constants, bounded spacing between training points, bounded training error within the barrier margin, and termination of the synthesis algorithm. Thus, guarantees should be compared in the light of their support and assumptions.

Assumptions inform how engineers handle design-time activities and run-time operation. At design time, engineers specify component and environment assumptions in assume-guarantee contracts~\cite{benvenisteContractsSystemDesign2018,incerPactiAssumeGuaranteeContracts2025}, compute them through assumption synthesis~\cite{anandComputingAdequatelyPermissive2023,pasareanuAssumptionGenerationLearningEnabled2023}, and link them to validation evidence in safety cases~\cite{koopmanCredibleAutonomySafety2019,dongReliabilityAssessmentSafety2023,patersonSafetyAssuranceMachine2025}. At run-time, monitors check whether assumptions hold on observed signals~\cite{mitschModelPlexVerifiedRuntime2016,ruchkinConfidenceCompositionMonitors2022}; when a primary controller's assumptions fail, Simplex architectures~\cite{wangRSimplexRobustControl2018} switch to a backup controller to keep the system in a safe set. However, using assumptions from published proofs is difficult for three reasons. First, assumptions can constrain unknown dynamics or future trajectories that monitors cannot directly check on observed signals~\cite{jhaModelCenteredAssuranceAutonomous2020}. Second, primary and backup controllers may share assumptions on the system or environment, so violating a shared assumption may invalidate the guarantees of both controllers~\cite{bratRuntimeAssuranceAeronautical2023}. Third, tools for contracts, assumption synthesis, and monitoring require formal specification languages, whereas published proofs state assumptions in prose and mathematical notation that these languages may not be able to express.

Assurance methods for data-driven CPS come from several research areas, including control theory, machine learning, formal verification, statistics, and systems engineering. In practice, engineers either choose among methods from these areas or combine them for a single system, such as formally verifying a learned controller~\cite{jafarpourIntervalReachabilityNonlinear2023} or calibrating statistical bounds for a learned predictor~\cite{lindemannFormalVerificationControl2025}. However, each area describes guarantees and assumptions using different mathematical formulations, from Lipschitz continuity in control theory to state abstractions in formal verification and probability distributions in machine learning. As a result, engineers struggle to compare guarantees and assumptions across areas. Formalizing these assumptions is also difficult, because existing specification languages express algebraic inequalities, temporal properties of signals, and probability bounds separately, whereas assuring a given system can require several of them together. To our knowledge, no survey systematically examines guarantees, assumptions, the links between them, and the formal specification of those assumptions across data-driven closed-loop CPS.

\subsection{Related Surveys}
\label{sec:related-surveys}

Previous surveys examine guarantees and assumptions within specific areas, as shown in Table~\ref{tab:related-surveys}. Surveys of learning-based control~\cite{brunkeSafeLearningRobotics2022,hewingLearningbasedModelPredictive2020}, neural certificates~\cite{dawsonSafeControlLearned2023}, data-driven MPC~\cite{berberichOverviewSystemstheoreticGuarantees2025}, and safety filters~\cite{hsuSafetyFilterUnified2024} explain how assumptions such as Lipschitz continuity, persistent excitation, and set invariance support stability or safety. In machine learning and statistics, surveys of safe reinforcement learning (RL)~\cite{zhaoStatewiseSafeReinforcement2023,guReviewSafeReinforcement2024} connect safety and optimality guarantees to assumptions on dynamics and Markov decision processes, while tutorials on conformal prediction~\cite{lindemannFormalVerificationControl2025} link probabilistic bounds to exchangeability of the data. For autonomous robots, systematic surveys compare formal verification and logics for specifying system properties~\cite{luckcuckFormalSpecificationVerification2019,azaiezRevisitingFormalMethods2025}. Other surveys examine verification of RL policies~\cite{landersDeepReinforcementLearning2023,marzariSurveyVerificationReinforcement2026}, verification and perception contracts for vision-based CPS~\cite{mitraFormalVerificationTechniques2025}, and assurance across the machine learning lifecycle~\cite{ashmoreAssuringMachineLearning2021}. Several of these surveys discuss the assumptions of specific theorems, algorithms, or verification methods. However, each organizes its analysis by method, publication, or lifecycle stage. Across closed-loop CPS, none of them systematically classifies guarantees and assumptions, traces how individual guarantees depend on assumptions, or analyzes how to specify those assumptions formally.

\DeclareRobustCommand{\introTableFull}{\mbox{\usefont{U}{wasy}{m}{n}\char32}}
\DeclareRobustCommand{\introTablePartial}{\mbox{\usefont{U}{wasy}{m}{n}\rlap{\char71}\char35}}
\DeclareRobustCommand{\introTableEmpty}{\mbox{\usefont{U}{wasy}{m}{n}\char35}}
\begin{table}[!tbp]
\caption{Comparison with related surveys on safe learning control, formal verification, and engineering assumptions (\introTableFull{} = systematic analysis, \introTablePartial{} = partial or illustrative coverage, \introTableEmpty{} = not analyzed).}
\label{tab:related-surveys}
\footnotesize
\setlength{\tabcolsep}{2.5pt}
\renewcommand{\arraystretch}{1.04}
\begin{tabularx}{\linewidth}{@{}>{\hsize=1.02\hsize\linewidth=\hsize\raggedright\arraybackslash}X>{\hsize=0.83\hsize\linewidth=\hsize\raggedright\arraybackslash}X>{\hsize=0.87\hsize\linewidth=\hsize\raggedright\arraybackslash}X>{\hsize=0.76\hsize\linewidth=\hsize\raggedright\arraybackslash}X>{\hsize=1.41\hsize\linewidth=\hsize\raggedright\arraybackslash}X>{\hsize=0.98\hsize\linewidth=\hsize\raggedright\arraybackslash}X>{\hsize=1.13\hsize\linewidth=\hsize\raggedright\arraybackslash}X@{}}
\toprule
\textbf{Survey} & \textbf{Scope} & \textbf{Review Type \mbox{(\# Papers)}} & \textbf{Unit of Analysis} & \textbf{Classification of Guarantees \& Assumptions} & \textbf{Links from Assumptions to Guarantees} & \textbf{Formal Specification of Assumptions} \\
\midrule
\textbf{Brunke et~al.~\cite{brunkeSafeLearningRobotics2022}} & Safe learning and RL & Narrative & Method family & \introTableEmpty{} & \introTablePartial~Summary table & \introTableEmpty{} \\
\addlinespace[0.8pt]
\textbf{Dawson et~al.~\cite{dawsonSafeControlLearned2023}} & Neural certificates & Narrative & Certificate type & \introTableEmpty{} & \introTablePartial~Selected derivations & \introTableEmpty{} \\
\addlinespace[0.8pt]
\textbf{Zhao et~al.~\cite{zhaoStatewiseSafeReinforcement2023}, Gu et~al.~\cite{guReviewSafeReinforcement2024}} & Safe RL & Narrative & RL algorithm & \introTableEmpty{} & \introTablePartial~Algorithm tables & \introTableEmpty{} \\
\addlinespace[0.8pt]
\textbf{Hsu et~al.~\cite{hsuSafetyFilterUnified2024}} & Safety filters & Tutorial & Filter formulation & \introTableEmpty{} & \introTablePartial~Filter derivations & \introTableEmpty{} \\
\addlinespace[0.8pt]
\textbf{Berberich and Allgöwer~\cite{berberichOverviewSystemstheoreticGuarantees2025}} & Data-driven MPC & Narrative & MPC formulation & \introTableEmpty{} & \introTablePartial~Selected theorems & \introTableEmpty{} \\
\addlinespace[0.8pt]
\textbf{Luckcuck et~al.~\cite{luckcuckFormalSpecificationVerification2019}, Azaiez et~al.~\cite{azaiezRevisitingFormalMethods2025}} & Robot verification & Systematic (63, 181) & Publication & \introTablePartial~System \& property formalisms & \introTableEmpty{} & \introTableEmpty{} \\
\addlinespace[0.8pt]
\textbf{Ashmore et~al.~\cite{ashmoreAssuringMachineLearning2021}} & ML lifecycle assurance & Narrative & Lifecycle stage & \introTableEmpty{} & \introTableEmpty{} & \introTableEmpty{} \\
\addlinespace[0.8pt]
\textbf{Landers and Doryab~\cite{landersDeepReinforcementLearning2023}} & Deep RL verification & Narrative & Verification method & \introTableEmpty{} & \introTablePartial~Worked examples & \introTableEmpty{} \\
\addlinespace[0.8pt]
\textbf{Mitra et~al.~\cite{mitraFormalVerificationTechniques2025}} & Vision-based CPS & Narrative & Perception method & \introTableEmpty{} & \introTablePartial~Perception contracts & \introTablePartial~Contract formalisms \\
\addlinespace[0.8pt]
\textbf{Lindemann et~al.~\cite{lindemannFormalVerificationControl2025}} & Conformal prediction & Tutorial & Verification or control task & \introTableEmpty{} & \introTablePartial~Selected theorems & \introTableEmpty{} \\
\addlinespace[0.8pt]
\textbf{Yang et~al.~\cite{yangAssumptionsTheirManagement2018}} & Software development & Mapping (134) & Publication & \introTablePartial~Software assumptions & \introTableEmpty{} & \introTablePartial~Documentation templates \\
\addlinespace[0.8pt]
\textbf{Li et~al.~\cite{liWhatDoesIt2025}} \emph{(our preprint)} & Closed-loop CPS & Non-random (104) & Assumption \& guarantee & \introTablePartial~Single-dimension tags & \introTablePartial~Category \mbox{co-occurrence} & \introTablePartial~Language features \\
\midrule
\textbf{This survey} & \textbf{\mbox{Data-driven} \mbox{closed-loop} CPS} & \textbf{Systematic (60, random sample)} & \textbf{Guarantee (356)} & \textbf{\introTableFull~\mbox{Multidimensional} taxonomies} & \textbf{\introTableFull~$A \to S \to G$ (1,898)} & \textbf{\introTableFull~Language requirements} \\
\bottomrule
\end{tabularx}
\end{table}

Other surveys examine assumptions and uncertainty without considering closed-loop guarantees. In software engineering, surveys analyze how projects document and manage assumptions~\cite{yangAssumptionsTheirManagement2018} and critique unrealistic assumptions in security research~\cite{ryanUnhelpfulAssumptionsSoftware2023}. In CPS modeling, a survey classifies how models represent uncertainty~\cite{makelburgSurveyingUncertaintyRepresentation2026}.

To connect assumptions with guarantees in closed-loop CPS, we conducted a preliminary exploration of 104 publications~\cite{liWhatDoesIt2025}. There, we selected publications without random sampling, classified guarantees and assumptions along a single dimension, tagged assumptions with language features (such as variables, inequalities, and quantifiers), and counted how often categories appeared together. However, without reconstructing each guarantee's support, that exploration mixed explicit and implicit assumptions and missed assumptions in equations and lemmas. Counting language features also stopped short of comparing to the capabilities of existing specification languages. In this survey, we screen Scopus records in random order, reconstruct the support and assumptions of each guarantee from equations, lemmas, and theorems, and evaluate specification languages against those assumptions.

\subsection{Research Questions and Contributions}
\label{sec:contributions}

We examine publications that establish rigorous guarantees for closed-loop CPS and use data to learn a component or calibrate an uncertainty bound. Across these publications, we investigate \textit{four research questions}: what properties guarantees establish, to which objects they apply, when they hold, and with what certainty (RQ1); what objects assumptions constrain and what kinds of conditions they impose (RQ2); what kinds of assumptions guarantees of each property depend on and how those assumptions differ across guarantees (RQ3); and what constructs are needed in a specification language to represent these assumptions (RQ4).

To answer these four questions, we make three contributions. First, we construct a \textit{dataset} and \textit{multidimensional taxonomies} of guarantees and assumptions across 60 publications (Sections~\ref{sec:methodology}--\ref{sec:assumptions}). We randomly order 3,382 unique Scopus records (2016--2025) and select the first 60 eligible publications, from which we extract 356 guarantees, 369 supports, 1,072 assumptions, and 1,898 links between assumptions and supports. We develop the taxonomies inductively from the first 50 publications and test them on the next 10. On a random sample of 12 publications coded independently by two authors, Cohen's $\kappa$ averages 0.79 across the taxonomy dimensions.

Second, we provide an \textit{empirical analysis of guarantees, assumptions, and the links between them} (Sections~\ref{sec:guarantees}--\ref{sec:comparison}). Using our taxonomies, we examine their distributions across the 60 publications. Beyond these distributions, we identify patterns and assurance gaps in how proofs connect learned components to closed-loop guarantees, how guarantees share assumptions, and which assumptions require validation for deployment.

Third, we identify \textit{requirements for specification languages} used in assume-guarantee contracts, assumption synthesis, and runtime monitoring (Section~\ref{sec:representation}). Most assumptions can be expressed with equations, inequalities, set membership, and properties such as Lipschitz continuity. However, the remaining assumptions require additional constructs, including quantifiers, temporal operators, probability distributions, and system architectures. We then evaluate existing specification and architecture languages to determine which of these constructs they support.

Finally, we present \textit{three lessons} for assuring data-driven CPS and \textit{four open research challenges} (OC1--OC4) in Section~\ref{sec:discussion}. These lessons clarify how data-driven learning complements model-based analysis, why proofs for learned components depart from contract-based design, and how engineers can identify which assumptions require validation. The open challenges call for composing statistical bounds across closed-loop trajectories, establishing the component properties assumed by closed-loop proofs, monitoring assumptions at runtime and recovering from violations, and combining assumption specifications for verification, synthesis, and monitoring.

%% file: sections/2_scope-and-definitions.tex
\section{Scope, Background, and Definitions}
\label{sec:scope}

Rigorous guarantees for data-driven CPS draw on the literature in control theory, formal verification, and machine learning. Below, we define our target population of publications, review the assurance methods used in them, and precisely define the units of analysis.

\subsection{Target Population and Eligibility Criteria}
\label{sec:population}

\begin{figure}[!tbp]
  \centering
  \includegraphics[width=0.90\linewidth]{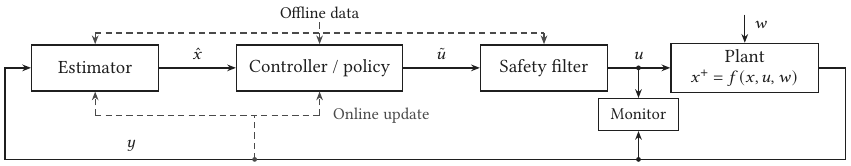}
  \caption{Closed-loop CPS architecture. Solid arrows show measurement $y$, state estimate $\hat{x}$, proposed control input $\tilde{u}$, applied control input $u$, and disturbance $w$; dashed arrows show offline data and online updates.}
  \Description{Block diagram of a closed-loop cyber-physical system. Along the forward path, an Estimator outputs state estimate x-hat to a Controller or policy, which outputs proposed input u-tilde to a Safety filter, which outputs control input u to a Plant governed by x-plus equals f(x, u, w) with exogenous disturbance w. Measurement y loops back from the Plant to the Estimator. A passive Monitor taps both u and y without modifying control inputs. Dashed arrows show Offline data entering the Estimator, Controller or policy, and Safety filter from above, and an Online update tapped from measurement y entering the Estimator and Controller or policy from below.}
  \label{fig:closed-loop-cps}
\end{figure}

We define our target population of publications using \textit{three eligibility criteria}. First, an eligible publication analyzes a closed-loop CPS (including physical autonomous systems), an individual component in its feedback loop, or a method that verifies or monitors them. This choice is motivated by the fact that in a wide variety of CPS, computation and physical dynamics interact in ``feedback loops where physical processes affect computations and vice versa''~\cite{leeCyberPhysicalSystems2008}. At each step, feedback components for perception, state estimation, planning, and control compute inputs from sensor measurements, and those inputs change future system states (Figure~\ref{fig:closed-loop-cps}). Since each action changes subsequent states, standalone machine-learning analyses that verify isolated models on fixed input distributions fall outside our scope~\cite{ashmoreAssuringMachineLearning2021}.

Second, an eligible publication considers a \emph{data-driven method}: it uses simulated or physical data either to produce a \emph{learned component} or to calibrate a rigorous \textit{uncertainty bound}. In the first case, a learned component, such as a neural controller, dynamics model, or certificate, is trained offline on stored data before deployment~\cite{paulsonApproximateClosedLoopRobust2020,jafarpourIntervalReachabilityNonlinear2023,longDistributionallyRobustPolicy2024}. A learned component can also update its parameters at runtime through an \emph{online parameter-update rule} driven by new measurements~\cite{somersOnlineAcceleratedDatadriven2024,obuzAdaptiveControlClass2024}. In the second case, even when the controller is analytical, observations are used to calibrate bounds such as conformal prediction quantiles~\cite{lindemannFormalVerificationControl2025} and runtime parameter intervals~\cite{fengAdaptiveShieldingParametric2025}. In contrast, purely model-based control and verification methods take differential equations, discrete state-transition models, and uncertainty bounds as given~\cite{althoffSetPropagationTechniques2021,luckcuckFormalSpecificationVerification2019}. Even if such publications use data for empirical evaluation, they fall outside our scope.

Third, an eligible publication establishes a \textit{rigorous guarantee} for the closed-loop system~\cite{paulsonApproximateClosedLoopRobust2020} or proves how its component, verification, or statistical result implies a closed-loop property. For instance, an interval reachability method for a neural controller meets this criterion because enclosing all reachable states inside a safe set proves closed-loop safety~\cite{jafarpourIntervalReachabilityNonlinear2023}. Without that link, a standalone component bound or computed state enclosure does not establish a closed-loop guarantee. In contrast, purely empirical data-driven CPS publications evaluate systems through simulations and physical trials alone. Since those evaluations test only finite trajectories, ``testing and simulation alone are insufficient'' to establish a rigorous guarantee~\cite{luckcuckFormalSpecificationVerification2019}, so such publications also fall outside our scope.

\subsection{Assurance Methods for Data-Driven CPS}
\label{sec:proof-methods}

CPS analyses represent how system state $x$ evolves under control input $u$ and disturbance $w$ using differential equations, discrete-time dynamics $x^{+} = f(x,u,w)$, or Markov decision processes. In Table~\ref{tab:proof-method-families}, we group the assurance methods used on these models into six widespread families. These families are not mutually exclusive, since individual publications often combine elements from different rows~\cite{paulsonApproximateClosedLoopRobust2020}.

\begin{table}[!tbp]
\caption{Typical families of methods for providing guarantees in data-driven CPS.}
\label{tab:proof-method-families}
\footnotesize
\setlength{\tabcolsep}{4pt}
\renewcommand{\arraystretch}{1.05}
\begin{tabularx}{\linewidth}{@{}>{\hsize=0.98\hsize\linewidth=\hsize\raggedright\arraybackslash}X >{\hsize=1.18\hsize\linewidth=\hsize\raggedright\arraybackslash}X >{\hsize=0.84\hsize\linewidth=\hsize\raggedright\arraybackslash}X l@{}}
\toprule
\textbf{Method Family} & \textbf{Core Mechanism} & \textbf{Typical Properties} & \textbf{Refs.} \\
\midrule
\textbf{Lyapunov, passivity, and certificate analysis} & Bounding how certificate functions (Lyapunov, barrier, storage, contraction) evolve along trajectories & Asymptotic stability, input-to-state stability, safety, accuracy &~\cite{brunkeSafeLearningRobotics2022,dawsonSafeControlLearned2023} \\
\addlinespace[1pt]
\textbf{Adaptive control and reinforcement learning} & Composite Lyapunov analysis of online parameter updates and Bellman dynamic programming & Signal boundedness, uniform ultimate boundedness, convergence, optimality &~\cite{brunkeSafeLearningRobotics2022,landersDeepReinforcementLearning2023} \\
\addlinespace[1pt]
\textbf{Reachability analysis, invariant sets, and MPC} & Reachable state enclosures, robust control invariant sets, and receding-horizon optimization & Soundness, safety, reachability, recursive feasibility &~\cite{althoffSetPropagationTechniques2021,berberichOverviewSystemstheoreticGuarantees2025} \\
\addlinespace[1pt]
\textbf{Abstraction-based verification and reactive synthesis} & Discrete-state abstraction, model checking, and safety games & Soundness, safety, controller existence &~\cite{luckcuckFormalSpecificationVerification2019,landersDeepReinforcementLearning2023} \\
\addlinespace[1pt]
\textbf{Runtime assurance} & Safety filtering and assumption monitoring & Safety, monitor soundness &~\cite{ashmoreAssuringMachineLearning2021,hsuSafetyFilterUnified2024} \\
\addlinespace[1pt]
\textbf{Statistical calibration} & Bayesian estimation and conformal prediction on offline or online data & Probabilistic error, coverage, and safety bounds &~\cite{brunkeSafeLearningRobotics2022,lindemannFormalVerificationControl2025} \\
\bottomrule
\end{tabularx}
\end{table}

Certificate analysis proves trajectory properties across continuous state spaces without solving nonlinear dynamics in closed form~\cite{brunkeSafeLearningRobotics2022}. These proofs bound how a scalar certificate changes along system trajectories, most commonly a Lyapunov function for stability or a barrier function for safety~\cite{dawsonSafeControlLearned2023}. A positive Lyapunov function $V(x) > 0$ decreases along trajectories to establish stability around an equilibrium, while a generalized decrease bound establishes input-to-state stability (ISS) under nonzero disturbances~\cite{paulsonApproximateClosedLoopRobust2020}. A barrier function enforces a similar inequality at set boundaries so that trajectories remain outside an unsafe region~\cite{nadaliTransferSafetyControllers2024}. In this way, inequalities on individual states can establish properties that hold over all future time. However, when a controller or certificate is trained offline on finite data, establishing those inequalities across an operating domain requires analytical bounds or verification~\cite{sunLearningCertifiedControl2021,longDistributionallyRobustPolicy2024}.

Adaptive control and reinforcement learning update controller parameters from system trajectories~\cite{brunkeSafeLearningRobotics2022,landersDeepReinforcementLearning2023}. Adaptive control proofs handle an online parameter-update rule by adding weight estimation error to $V(x)$ in a composite Lyapunov function~\cite{somersOnlineAcceleratedDatadriven2024}. This composite analysis establishes uniform ultimate boundedness when the Lyapunov function decreases outside a bounded neighborhood of the equilibrium. Such proofs can bound weight error through persistent excitation, which requires regressor signals to span the parameter space over each moving time window. In contrast, reinforcement learning proofs analyze iterative Bellman updates to bound suboptimality~\cite{carmonaMODELFREEMEANFIELDREINFORCEMENT2023}.

Reachability analysis and model predictive control (MPC) enforce constraints directly over sets of states~\cite{althoffSetPropagationTechniques2021}. Forward reachability analysis computes an over-approximation of all states reachable from an initial set under bounded disturbances over a finite horizon~\cite{jafarpourIntervalReachabilityNonlinear2023}. MPC maintains constraints over an unbounded horizon by re-solving a finite-horizon optimization at each step inside a robust control invariant set $C$~\cite{paulsonApproximateClosedLoopRobust2020}. Every state $x \in C$ admits an input $u \in U$ keeping $f(x,u,w) \in C$ for all $w \in W$. This one-step invariance keeps the MPC optimization solvable at every future step, which guarantees recursive feasibility.

Abstraction-based verification methods check whether a closed-loop system satisfies a formal specification~\cite{luckcuckFormalSpecificationVerification2019}. Typical specifications express safety or reachability properties in temporal logic. A model checker verifies these properties on a discrete-state abstraction of the system, such as a finite-state machine or Markov decision process. Such verification is ``sound, meaning everything that is provable is genuinely true''~\cite{landersDeepReinforcementLearning2023}, although over-approximation can leave a check inconclusive. In contrast, reactive synthesis algorithms construct a controller that satisfies the specification, for example by computing a winning set in a two-player safety game~\cite{neiderLearningbasedSynthesisSafety2019}.

Runtime assurance includes safety filters and monitors (Figure~\ref{fig:closed-loop-cps})~\cite{ashmoreAssuringMachineLearning2021,hsuSafetyFilterUnified2024}. Engineers add these components when guarantees from offline analysis do not hold across the operating domain. A safety filter (also called a shield) modifies a policy's control input whenever that input would drive the state outside a safe invariant set~\cite{didierAdaptiveModelPredictive2021}. In contrast, a monitor checks whether verification assumptions hold on observed signals without modifying control inputs~\cite{ruchkinConfidenceCompositionMonitors2022}. Both filters and monitors can use either deterministic or probabilistic bounds~\cite{mitschModelPlexVerifiedRuntime2016,fengAdaptiveShieldingParametric2025}.

Statistical calibration methods compute uncertainty bounds at confidence level $1-\delta$ from either offline datasets or online measurements~\cite{lindemannFormalVerificationControl2025}. For example, Gaussian process regression uses a Bayesian prior over unknown functions to obtain posterior confidence intervals~\cite{ostafewRobustConstrainedLearningbased2016}. Without a parametric prior, conformal prediction ranks a test score against exchangeable calibration scores to establish marginal coverage at level $1-\delta$~\cite{sunLearningCertifiedControl2021}. In closed-loop CPS, engineers either compute these bounds on full trajectories or use them to constrain uncertain terms in proofs of stability, reachability, or safety~\cite{lindemannFormalVerificationControl2025,longDistributionallyRobustPolicy2024}.

\subsection{Guarantees, Supports, and Assumptions}
\label{sec:guarantee-definition}
\label{sec:assumption-definition}

Publications in data-driven CPS rarely claim that ``the system is safe'' or ``the controller is stable'' without qualification. Instead, an eligible publication establishes a \emph{guarantee} $G$ through an identifiable \emph{support} $S$, and that support depends on stated \emph{assumptions} (each denoted $A$). An individual guarantee is our primary unit of analysis, and each publication may prove several guarantees over different contexts. In this survey, we reconstruct \emph{links} ($A \to S \to G$) by identifying the assumptions each support uses to establish a guarantee. Table~\ref{tab:survey-units} gives our operational definitions, inclusion criteria, and main exclusions for these four units.

\begin{table}[!htbp]
\caption{Definitions, inclusion criteria, and exclusions for our four units of analysis.}
\label{tab:survey-units}
\footnotesize
\setlength{\tabcolsep}{4pt}
\renewcommand{\arraystretch}{1.05}
\begin{tabularx}{\linewidth}{@{}l >{\hsize=1.00\hsize\linewidth=\hsize\raggedright\arraybackslash}X >{\hsize=0.98\hsize\linewidth=\hsize\raggedright\arraybackslash}X >{\hsize=1.02\hsize\linewidth=\hsize\raggedright\arraybackslash}X@{}}
\toprule
\textbf{Unit} & \textbf{Definition} & \textbf{Inclusion Criterion} & \textbf{Exclusions} \\
\midrule
\textbf{Guarantee} ($G$) & A claim that a property holds for a closed-loop CPS, a feedback component, or an assurance or learning method & Stated precisely and established by a support $S$ in the publication & Simulation or benchmark results, method descriptions, design goals, expressiveness of a model class, and unsupported claims (e.g., calling a controller ``safe'') \\
\addlinespace[1pt]
\textbf{Support} ($S$) & A proof, certificate argument, verification or synthesis procedure, or runtime mechanism that establishes $G$ & Steps establishing $G$ are given explicitly in the publication (one $G$ may have multiple supports) & Unproved or restated claims, and cited results not applied to the analyzed system \\
\addlinespace[1pt]
\textbf{Assumption} ($A$) & A condition on which a support $S$ depends & Stated in the publication or mathematically required by its equations and proofs, whether or not labeled ``Assumption'' & Notation, definitions, fixed parameters, unused experimental settings, earlier lemmas or theorems, and assumptions inferred solely from domain knowledge \\
\addlinespace[1pt]
\textbf{Link} ($A \to S \to G$) & Direct use of assumption $A$ by support $S$ to establish guarantee $G$ & $S$ explicitly uses $A$ for that $G$, checked separately per support & Indirect assumptions from earlier steps, and assumptions in the publication not used by $S$ \\
\bottomrule
\end{tabularx}
\end{table}

We draw two distinctions from Table~\ref{tab:survey-units} to guide our comparisons across publications. First, we distinguish three \emph{guarantee scopes}---\emph{system}, \emph{component}, and \emph{method guarantees}. A system guarantee states a property of the closed-loop CPS (e.g., set invariance), whereas a component guarantee states a property of one feedback component (e.g., estimator convergence). A method guarantee links an algorithm output or analytical construction to such a property, as when a reachable set contains all trajectories~\cite{jafarpourIntervalReachabilityNonlinear2023} or a calibrated quantile bounds a test score at rate $1-\delta$~\cite{sunLearningCertifiedControl2021}. When recording each guarantee, we include its domain restrictions, time horizon, confidence level, and error tolerance so that local claims are not conflated with global ones. Second, later proofs often build on earlier results. An earlier lemma proves $A_1 \land A_2 \Rightarrow G_1$, and a downstream theorem proves $G_1 \land A_3 \Rightarrow G_2$~\cite{obuzAdaptiveControlClass2024,xiaoBuildingThermalModeling2023}. In such chains, $G_1$ forms part of the support for $G_2$ and also counts as its own guarantee if it independently meets the criteria in Table~\ref{tab:survey-units}. Here, the proof of $G_2$ uses the lemma's conclusion $G_1$ without invoking the lemma's assumptions $A_1$ and $A_2$ again. We therefore count only $A_3$ as a \emph{direct assumption} of $G_2$.

For instance, Theorem 1 of Paulson and Mesbah~\cite{paulsonApproximateClosedLoopRobust2020} illustrates our categorizations on discrete-time dynamics $x^{+} = Ax + Bu + w$ under state constraints $X$, input constraints $U$, and disturbances $w \in W$. At each step, a trained neural network proposes an action, and a projection maps it onto inputs in $U$ keeping $x^{+} \in C$ for all $w \in W$. Theorem 1 establishes a deterministic system guarantee---for every initial state $x_0 \in C$, the closed-loop system maintains recursive feasibility and satisfies $X$ and $U$ at all future steps. Its inductive proof forms the support and builds on an intermediate invariance step for admissible inputs. We link that proof to four direct assumptions---the disturbed linear dynamics, robust control invariance of $C \subseteq X$, valid projection onto admissible inputs at each $x \in C$, and initialization $x_0 \in C$. Since projection enforces admissibility online, the proof does not assume a bound on the network's approximation error. In Paulson and Mesbah's numerical example, the sizes of the training and validation sets (1,000 states each) are not used in the proof of Theorem 1, so we do not record those sizes as assumptions.

\phantomsection\label{sec:boundaries}
We note four caveats when interpreting our findings. First, we record each support as stated, without checking whether it is mathematically correct or whether the resulting guarantee holds in deployment. Second, we do not evaluate whether an assumption is realistic or holds in practice. Third, a recorded link ($A \to S \to G$) means only that support $S$ uses the assumption $A$, but this does not make $A$ necessary for every possible proof of $G$. Fourth, when an assumption is violated (such as $x_0 \notin C$ in~\cite{paulsonApproximateClosedLoopRobust2020}), that support no longer applies, even though the property in $G$ could still hold.

%% file: sections/3_survey-methodology.tex
\section{Survey Methodology}
\label{sec:methodology}

Our methodology follows systematic review guidelines~\citep{kitchenhamGuidelinesPerformingSystematic2007}. Unlike systematic mapping studies~\citep{petersenGuidelinesConductingSystematic2015}, which classify whole publications, we classify individual guarantees and assumptions within each publication. We first state our research questions. We then describe how we selected the corpus, extracted guarantees, supports, and assumptions, developed the taxonomies, and analyzed and synthesized the results.
 
\subsection{Research Questions}
\label{sec:study-design}

We analyze the guarantees, supports, and assumptions in our corpus to answer four research questions.

\textbf{RQ1 (Guarantees, Section~\ref{sec:guarantees}).} What properties do guarantees establish, to which objects do they apply, when do they hold, and with what certainty? How do guarantees differ when training components vs. calibrating bounds?

\textbf{RQ2 (Assumptions, Section~\ref{sec:assumptions}).} What objects do assumptions constrain, and what kinds of conditions do they impose on those objects? Which assumptions can be checked before deployment, and which have to be validated on the physical system or its operating environment?

\textbf{RQ3 (Links between assumptions and guarantees, Section~\ref{sec:comparison}).} What kinds of assumptions do guarantees of each property depend on, and how do these assumptions differ from one guarantee to another?

\textbf{RQ4 (Representation requirements, Section~\ref{sec:representation}).} What constructs are needed in a specification language to represent these assumptions?

\subsection{Corpus Selection}
\label{sec:corpus-selection}

\begin{figure}[!tbp]
  \centering
  \includegraphics[width=0.92\linewidth]{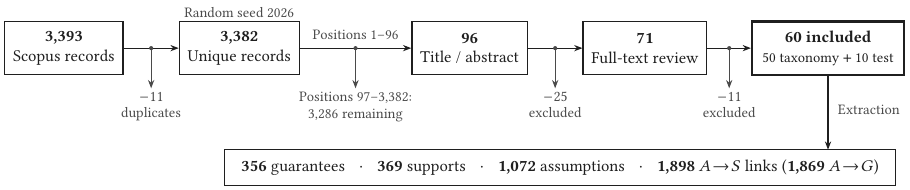}
  \caption{Corpus selection from Scopus (2016--2025) and extraction of guarantees, supports, assumptions, and links. Of the 200 records screened, the first 96 yielded the 60 eligible publications selected for extraction.}  \Description{We removed 11 duplicates from 3,393 Scopus records and randomly ordered the remaining 3,382 using seed 2026. Among the first 96 records, we excluded 25 at title and abstract screening and reviewed 71 full texts. After 11 further exclusions, 60 publications remained. We used the first 50 to develop the taxonomies and the next 10 to test them. The figure shows the remaining 3,286 records (positions 97 through 3,382) as a single group. From the 60 included publications, we extracted 356 guarantees, 369 supports, 1,072 assumptions, and 1,898 links between assumptions and supports (1,869 pairs of assumptions and guarantees).}
  \label{fig:selection-flow}
\end{figure}

Our corpus consists of 60 publications selected from Scopus. Figure~\ref{fig:selection-flow} shows how we selected these publications and what we extracted from them.

\emph{Eligibility.} Each Scopus record describes one publication, and a publication is eligible if it meets all three criteria in Section~\ref{sec:population}. Such a publication analyzes a closed-loop CPS, feedback component, or assurance method; uses data to learn a component or calibrate an uncertainty bound; and establishes a rigorous closed-loop guarantee or proves that its result implies one. We restricted our Scopus search to English-language journal articles, conference papers, and book chapters published from 2016 through 2025.

\emph{Search query and Scopus records.} We developed and tested our search query against a reference set of 47 eligible publications from our preliminary survey~\citep{liWhatDoesIt2025}. The query combines three groups of search terms for closed-loop CPS, data-driven learning and calibration, and verification and guarantees. We did not add terms specific to individual publications in that set. The final query retrieved 42 of the 47 publications (89.4\%). The Scopus export contained 3,393 records. We removed 11 duplicates by matching Scopus identifiers, DOIs, titles, publication years, and abstracts, which left 3,382 unique records, each corresponding to one publication.

\emph{Screening process.} We randomly ordered the 3,382 unique records using a fixed seed (2026) and screened the first 200 titles and abstracts against the three eligibility criteria. Whenever eligibility was unclear from the title and abstract, we advanced the record to full-text review; if it remained unclear in the full text, we resolved it through discussion among the authors. We excluded 26 records based on their titles and abstracts and another 37 after reviewing 174 full texts, leaving 137 eligible publications.

\emph{Stopping criterion.} We extracted guarantees, supports, and assumptions from eligible publications in screening order. After the first 50 publications, our stopping criterion was a batch of 10 publications that required no additional taxonomy categories. The next 10 met this criterion, so we stopped extraction at 60 publications. The 60th eligible publication was the 96th record screened.

\subsection{Extraction of Guarantees, Supports, and Assumptions}
\label{sec:data-extraction}

From each of the 60 publications, we extracted the guarantees, their supports, and the direct assumptions on which those supports depend. Table~\ref{tab:extraction-fields} lists the fields for each record type.

\begin{table}[!tbp]
\caption{Record types and fields in our extraction schema.}
\label{tab:extraction-fields}
\footnotesize
\setlength{\tabcolsep}{4pt}
\renewcommand{\arraystretch}{1.05}
\begin{tabularx}{\linewidth}{@{}l X@{}}
\toprule
\textbf{Record Type} & \textbf{Fields} \\
\midrule
\textbf{Publication} & Publication ID, DOI, title, authors, publication year, and venue \\
\addlinespace[1pt]
\textbf{Guarantee} & Guarantee ID, statement (with its domain, time horizon, probability level, and error tolerance), claimed property, guaranteed object, guarantee scope, source evidence, equation numbers, and page numbers \\
\addlinespace[1pt]
\textbf{Support} & Support ID, supported guarantee ID ($S \to G$ link), summary of how the proof, certificate, verification procedure, or runtime mechanism establishes the guarantee, and page numbers \\
\addlinespace[1pt]
\textbf{Assumption} & Assumption ID, statement, object, IDs of supports that use the assumption ($A \to S$ links), and source evidence, equation numbers, and page numbers for the assumption and each link \\
\bottomrule
\end{tabularx}
\end{table}

\emph{Extraction procedure.} We began by reading each publication to understand the system under study, how the authors used data, and their main results. We then applied the criteria in Table~\ref{tab:survey-units} to determine which results qualified as guarantees. When a theorem established several independent conclusions, we assessed each one separately.

Starting from the statement of each guarantee, we worked backward through the proof or other argument to determine how the authors established it. This sometimes required consulting equations, algorithms, and earlier results elsewhere in the publication. We recorded each distinct argument as a separate support for the guarantee.

As we followed each argument, we identified the conditions on which it directly depended. Some of these conditions were explicitly labeled as assumptions, while others appeared in the system model, controller equations, parameter bounds, or accompanying text. In either case, we included only conditions stated in the publication or mathematically required by its equations and proofs and did not infer additional assumptions from domain knowledge. When several supports in the same publication relied on the same assumption, we recorded it once and linked it to each of those supports.

\emph{Extraction checks.} We re-read each publication for missed guarantees and assumptions and checked that every guarantee had a support, every assumption linked to at least one support, and every record included page numbers.

Across the 60 publications, we extracted 356 guarantees, 369 supports, and 1,072 assumptions, with 1,898 links between assumptions and supports (1,869 distinct pairs of assumptions and guarantees).

\subsection{Taxonomy Development}
\label{sec:taxonomy-development}

Each guarantee has one or more of the three scopes defined in Section~\ref{sec:guarantee-definition} and is classified along four dimensions---\emph{property}, \emph{object}, \emph{temporal pattern}, and \emph{certainty}. Each assumption is classified along two dimensions---\emph{object} (what the assumption constrains) and \emph{kind of condition} (what restriction it imposes).

We developed the categories for these six dimensions inductively from the first 50 publications using the constant comparative method~\citep{glaserDiscoveryGroundedTheory1967}. We began with initial codes and compared the guarantees and assumptions with the same code to merge, split, and refine categories. For each category, we documented a definition, inclusion and exclusion criteria, and examples in a codebook. Whenever it was unclear which category applied, we added a decision rule to the codebook and re-coded earlier guarantees and assumptions after each revision. Each guarantee and assumption received every applicable category on each dimension except certainty, whose two categories (deterministic and stochastic) are mutually exclusive.

We tested the codebook on the next 10 publications (76 guarantees and 229 assumptions). In the final coding, every category assigned to these guarantees and assumptions also appeared in the first 50 publications.

To check coding consistency, a second author independently coded 12 randomly selected publications (20\% of the corpus; 74 guarantees and 209 assumptions) with the codebook. We computed Cohen's $\kappa$~\citep{cohenCoefficientAgreementNominal1960} for each dimension and pooled binary decisions across categories on multi-label dimensions. Both raters classified all 74 guarantees as deterministic (100\% agreement), and $\kappa$ averaged 0.79 across the other five dimensions (0.59 to 0.91). Table~\ref{tab:coding-consistency} reports agreement for each taxonomy dimension.

\subsection{Analysis and Synthesis}
\label{sec:analysis-synthesis}

Our tables and counts distinguish individual guarantees and assumptions from category assignments. Since guarantees and assumptions can receive multiple categories on any dimension except certainty, the sum of the category percentages can exceed 100\%. For RQ1 and RQ2, we computed category distributions across all 356 guarantees and 1,072 assumptions (Tables~\ref{tab:guarantee-taxonomy} and~\ref{tab:assumption-taxonomy}) and cross-tabulated pairs of dimensions. We also inspected the theorem statements, supports, and assumptions in the publications. For RQ1, we compared how learning components and calibrating bounds change guarantees, and for RQ2, we separated assumptions that can be checked before deployment from those that restrict the physical system and operating environment.

For RQ3, we analyzed the 1,898 links between supports and their direct assumptions. From these links, we traced how supports combine direct assumptions with intermediate lemmas, counted direct assumptions per guarantee across scopes and properties, and measured how often guarantees for different properties within a publication share the same assumption.

For RQ4, we reviewed all 1,072 assumption statements to determine what language constructs they require. We first separated assumptions that can be expressed using only Boolean connectives and atomic predicates over variables, functions, and sets from those that require additional constructs. We then grouped those additional constructs across assumptions and checked which constructs existing specification and architecture languages provide.

\emph{Replication materials.} The separate replication package for the journal submission includes the Scopus query, screening log, dataset, codebook, inter-rater reliability results, and a script to reproduce the reported counts.

%% file: sections/4_guarantees.tex
\section{Guarantees (RQ1)}
\label{sec:guarantees}

Across our 60-publication corpus, we extracted 356 guarantees established by 369 supports. In Table~\ref{tab:guarantee-taxonomy}, we classify these 356 guarantees across the three guarantee scopes from Section~\ref{sec:guarantee-definition} and the four taxonomy dimensions from Section~\ref{sec:taxonomy-development}. Since one guarantee can combine multiple scopes, properties, objects, or horizons, each record receives every applicable label except on certainty, which is mutually exclusive. System guarantees make up 48.9\% of all guarantees, while deterministic conclusions (94.1\%) far outnumber stochastic ones (5.9\%). Among the nine properties, stability (30.1\%), convergence (25.6\%), and accuracy (23.0\%) form the three largest groups. Below, we examine \textit{three recurring patterns} in how learned components and online parameter updates change the properties and certainty of these guarantees (G1--G3).

\begin{table}[!tbp]
\caption{Taxonomy and distribution of the 356 guarantees across 60 publications.}
\label{tab:guarantee-taxonomy}
\scriptsize
\setlength{\tabcolsep}{3.4pt}
\renewcommand{\arraystretch}{1.00}
\begin{tabularx}{\linewidth}{@{}>{\raggedright\arraybackslash}p{1.12cm} >{\raggedright\arraybackslash}p{1.88cm} >{\hsize=1.24\hsize\linewidth=\hsize\raggedright\arraybackslash}X >{\hsize=0.76\hsize\linewidth=\hsize\raggedright\arraybackslash}X r r@{}}
\toprule
\textbf{Dimension} & \textbf{Category} & \textbf{Definition} & \textbf{Examples} & \textbf{Count} & \textbf{\%} \\
\midrule
Guarantee scope & System guarantee & States a property of the closed-loop CPS & Closed-loop set invariance, bounded tracking error & 174 & 48.9 \\
\addlinespace[0.6pt]
 & Method guarantee & Links an algorithm output or analytical construction to a system or component property & Sound enclosure of the reachable set, calibrated quantile bound & 114 & 32.0 \\
\addlinespace[0.6pt]
 & Component guarantee & States a property of an individual feedback component & Observer convergence, estimator error bound & 110 & 30.9 \\
\midrule
Property & Stability & Boundedness, proximity to an equilibrium or trajectory, or input-output dissipativity & Lyapunov stability, ISS, ultimate boundedness, passivity & 107 & 30.1 \\
\addlinespace[0.6pt]
 & Convergence & Approach to a target across time, steps, or samples, or reaching and remaining at it in finite time & Tracking error $e(t) \to 0$, finite-time settling, $Q$-iterate limit & 91 & 25.6 \\
\addlinespace[0.6pt]
 & Accuracy & Exact equivalence, bounded error, or tighter agreement against an independent reference & $\lVert e\rVert \le \varepsilon$, prescribed error funnel, controller equivalence & 82 & 23.0 \\
\addlinespace[0.6pt]
 & Safety & Invariance within admissible operating sets or avoidance of unsafe or singular regions & Safe-set forward invariance, obstacle or singularity avoidance & 50 & 14.0 \\
\addlinespace[0.6pt]
 & Existence and uniqueness & Solvability, infeasibility, uniqueness, completeness, or well-posedness under stated requirements & MPC recursive feasibility, unique ODE solution, identifiability & 49 & 13.8 \\
\addlinespace[0.6pt]
 & Soundness & Validity of every verdict, or conservative containment of all true trajectories or parameters & Reachable over-approximation, verified barrier validity & 39 & 11.0 \\
\addlinespace[0.6pt]
 & Optimality & Attainment of an optimal value, a bounded suboptimality gap, or objective improvement over a comparator & $J = J^{\star}$, $J - J^{\star} \le \varepsilon$, monotone $Q$-improvement & 26 & 7.3 \\
\addlinespace[0.6pt]
 & Reachability & Finite-time or finite-step arrival in a target or terminal set without requiring permanence & $k$-step target arrival, MPC terminal-set arrival & 8 & 2.2 \\
\addlinespace[0.6pt]
 & Performance & Qualitative smoothness, chattering elimination, signal attenuation, or size-independent runtime & Chattering-free control, vibration attenuation & 6 & 1.7 \\
\midrule
Object & Cost, value, and error & Objective, value, or certificate functions, and error quantities, weights, or regions & Cost $J$, tracking error $e$, Lyapunov $V(x)$, barrier $h(x)$ & 155 & 43.5 \\
\addlinespace[0.6pt]
 & System or component & Dynamics models, feedback mappings, and parameter values, estimates, or sets & Dynamics model $f$, policy $\pi$, parameter set $\Theta$ & 143 & 40.2 \\
\addlinespace[0.6pt]
 & Closed-loop and exogenous signals & States, inputs, outputs, disturbances, references, signal estimates, event times, and state sets & State $x(t)$, input $u(t)$, disturbance $w(t)$, trigger times & 128 & 36.0 \\
\addlinespace[0.6pt]
 & Computation & Optimization, learning, or verification problems, their procedures or settings, and stored datasets & MPC problem, synthesis procedure, calibration dataset & 17 & 4.8 \\
\midrule
Temporal pattern & Point/range & Holds at a specified time or step, or at every time or step in a stated horizon & $x(t) \in C$ for all $t \ge 0$, $Q_{k+1} \ge Q_k$ at each step & 167 & 46.9 \\
\addlinespace[0.6pt]
 & Atemporal & Holds without indexing over physical time or procedure steps & Lipschitz map on $D$, $x \in C \Rightarrow f(x,\pi(x)) \in C$ & 123 & 34.6 \\
\addlinespace[0.6pt]
 & Asymptotic & Holds as a limit, $\limsup$, or $\liminf$ as time or steps progress & $e(t) \to 0$ as $t \to \infty$, $\limsup_{t\to\infty}\lVert e(t)\rVert \le b$ & 89 & 25.0 \\
\addlinespace[0.6pt]
 & Eventually & Holds at some finite time or step, within a deadline or step bound, or after some finite time & Arrival at $T(x_0) < \infty$, $\lVert e(t)\rVert \le b$ for all $t \ge T$ & 52 & 14.6 \\
\midrule
Certainty & Deterministic & Conclusion holds without any stochastic qualification across its stated domain & Invariance for all $w \in W$, exact Lyapunov decrease & 335 & 94.1 \\
\addlinespace[0.6pt]
 & Stochastic & Conclusion states or is qualified by a probability, distribution, dependence, or moment & $\mathbb{P}(\text{safe}) \ge 1-\delta$, almost-sure limit, mean-square bound & 21 & 5.9 \\
\bottomrule
\end{tabularx}
\end{table}

\subsection{G1. Learned components do not automatically inherit guarantees from idealized solutions}
\label{sec:guarantees-learned-approximations}

A learned component that approximates an idealized solution does not automatically inherit its guarantees. Here, an idealized solution is an exact mathematical object (e.g., an optimal policy, value function, nominal controller, or control barrier function) whose guarantee holds without approximation error. However, the learned component may introduce approximation error, which can invalidate closed-loop stability or constraint satisfaction~\citep{longDistributionallyRobustPolicy2024,wangRobustIncrementalLearning2025,paulsonApproximateClosedLoopRobust2020}. Therefore, the learned component requires a separate guarantee, which tends to conclude a weaker or different property or maintain the same property only under added conditions.

\emph{Corpus evidence.} In our 356-guarantee corpus, 34 guarantees (9.6\%) for learned components have an idealized counterpart on the same system, and none maintains the same property without added conditions. Of these 34 guarantees, 11 (32.4\%) conclude a weaker property, 5 (14.7\%) conclude a different property, and 18 (52.9\%) maintain the same property only under added conditions. For each of the 34 comparisons, we recorded the source and the rationale for the classification in the replication package.

\emph{Interpretation.} The proof for an idealized solution may rely on a Lyapunov, barrier, or Bellman condition. If approximation error violates that condition, the original proof no longer applies to the learned component. 

Across the 11 weaker guarantees, the idealized solution's property is relaxed in \textit{three ways}. First, convergence to an equilibrium relaxes to convergence to a bounded neighborhood. Since the Lyapunov decrease condition holds only outside that neighborhood, the guarantee concludes convergence to a $\delta$-ball~\citep{longDistributionallyRobustPolicy2024} or uniform ultimate boundedness~\citep{somersOnlineAcceleratedDatadriven2024,yangSelflearningRobustOptimal2018}. Second, invariance of a nominal safe set relaxes to invariance of a larger set. Since approximation error adds a positive error term to input-to-state stability and input-to-state safety bounds, convergence holds only locally, and the safe set can enlarge beyond the nominal one~\citep{marchiSafetyStabilityGuarantees2022}. Third, exact optimality relaxes to a high-probability error bound. Since finite samples and grid discretization introduce error into Bellman comparisons in tabular Q-learning, the learned Q-table is bounded within an error tolerance of the optimal Q-function with probability at least $1-\delta$~\citep{carmonaMODELFREEMEANFIELDREINFORCEMENT2023}.

The other 5 guarantees conclude a different property altogether. When approximation error prevents exact optimality or exact tracking, a guarantee can still hold for algorithm convergence, stability, or signal energy without bounding loss in the counterpart's property. Therefore, these guarantees replace exact policy optimality with algorithm convergence cited from an earlier proof~\citep{liReinforcementLearningBased2023}, exact step tracking with robust stability under modeling error~\citep{sunHighPerformanceControlBearingless2016}, and asymptotic tracking with $L_2$ energy, square-integrability, and induced-gain bounds~\citep{el-sousyAdaptiveNonlinearDisturbance2018}.

The remaining 18 guarantees maintain the same property through \textit{three forms} of added conditions. First, some conditions reduce approximation error to zero on a region or over time. On a verified invariant region, a neural controller's final-layer weights are modified to match the nominal feedback law exactly~\citep{kargStabilityFeasibilityNeural2020}. Over time, parameter estimation errors converge to zero along precompact solutions under persistent excitation. With a sufficiently small positive controllability margin, the applied input then approaches the optimal feedback input plus the exploration dither signal~\citep{bossoOnPolicyDataDrivenLinear2025}. In another example, once the learned model converges, constrained actor outputs maintain stability~\citep{zhangQLearningBasedModelPredictive2020}. Second, other conditions bound approximation error in magnitude or energy. When its magnitude is bounded, a sliding-mode gain in the discontinuous control law~\citep{chenAdaptiveRBFPIDSMCControl2021} or a robust control-barrier quadratic program~\citep{brunkeBarrierBayesianLinear2022} compensates for that bound. When its total energy ($L_2$) is bounded, zero tracking error follows from Barbalat's lemma~\citep{el-sousyAdaptiveNonlinearDisturbance2018}. Third, input constraints restrict the control input to an admissible set without bounding the approximation error. For instance, a controller can either satisfy terminal constraints by clipping a learned policy's output~\citep{wangRobustIncrementalLearning2025} or maintain recursive feasibility by projecting a neural network's output onto a set of admissible inputs~\citep{paulsonApproximateClosedLoopRobust2020}.

\subsection{G2. Most guarantees are deterministic although the components are learned from data}
\label{sec:guarantees-certainty}

Although every publication in our corpus uses data to learn a component or to calibrate an uncertainty bound, most guarantees are deterministic. A deterministic guarantee states that a property holds without any stochastic qualification, whereas a stochastic guarantee states a probability bound, an almost-sure property, or a moment bound. When sampled data, noisy measurements, or randomized training are used, estimation error is uncertain, so one might expect the resulting guarantees to be stochastic. However, most proofs in our corpus do not model that error probabilistically. Instead, they analyze components without learning, use deterministic online update equations, or impose worst-case bounds and input constraints.

\begin{figure}[tbp]
  \centering
  \includegraphics[width=0.92\linewidth]{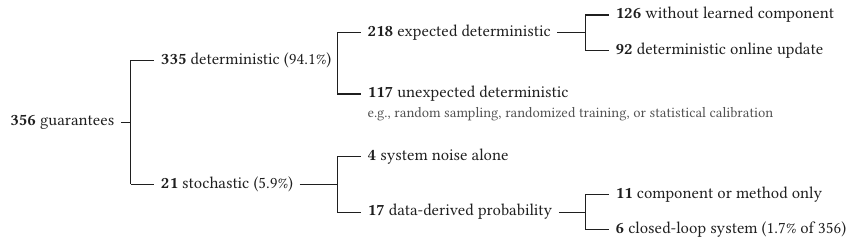}
  \caption{Distribution of the 356 guarantees across deterministic and stochastic categories.}
  \Description{The tree divides 356 guarantees into 335 deterministic (94.1 percent) and 21 stochastic (5.9 percent). A deterministic result was expected in 218 cases. Of these, 126 involve no learned component and 92 use deterministic online updates. The other 117 cases include guarantees involving random sampling, randomized training, or statistical calibration. For 4 of the 21 stochastic guarantees, the probability depends only on system noise. For the other 17, it depends at least partly on the sampled data. Of these 17, 11 apply only to a component or method and 6 apply to the closed-loop system (1.7 percent of all 356 guarantees).}
  \label{fig:certainty-tree}
\end{figure}

\emph{Corpus evidence.} In our 356-guarantee corpus, only 21 guarantees (5.9\%) are stochastic, and 335 guarantees (94.1\%) are deterministic (Figure~\ref{fig:certainty-tree}). Based on how data is used in each analysis, we divide those 335 deterministic guarantees into two groups. In 218 cases (65.1\%), we expect a deterministic guarantee because either no learned component is analyzed or parameters are updated online via deterministic equations. The remaining 117 deterministic guarantees (34.9\%) include cases in which random sampling, randomized training, or statistical calibration might lead us to expect a stochastic guarantee.

\emph{Interpretation.} We discuss the two deterministic groups first (A and B) and end this subsection with stochastic guarantees (C).

\emph{A. When deterministic guarantees are expected.} Of these 218 guarantees, 126 (57.8\%) apply to baseline models, idealized solutions, or auxiliary lemmas without a learned component, and 92 (42.2\%) apply to learned components updated online by deterministic differential or difference equations.

In the first group, for example, one proof assumes noise-free input-output data~\citep{wangjianhongZonotopeParameterIdentification2019}. In the second group, an online parameter-update rule computes each weight change as a deterministic function of measured system signals. Some online methods still include random steps, such as random weight initialization~\citep{maiIntelligentControlProsthetic2016} or random selection of historical states~\citep{yangSelflearningRobustOptimal2018}. However, their proofs do not bound the probability that these random steps succeed. Instead, they assume deterministic conditions, such as a constant bound on approximation error~\citep{jabbariaslAdaptiveNeuralNetwork2017,elhakiNeuralNetworkbasedTarget2018}, persistent excitation~\citep{somersOnlineAcceleratedDatadriven2024}, or a rank condition on stored data~\citep{yangSelflearningRobustOptimal2018,obuzAdaptiveControlClass2024}. Under these conditions, the guarantee is deterministic even when the algorithm includes random steps.

\emph{B. When deterministic guarantees are unexpected.} The other 117 deterministic guarantees include those for components trained on randomly sampled data, randomized training algorithms, or statistically calibrated bounds.

Most of these guarantees are deterministic because standard CPS proofs (e.g., Lyapunov or barrier proofs) require conditions that hold at every state in the domain. For example, when a Lyapunov decrease condition holds only with high probability at each state, a closed-loop guarantee requires an additional stochastic-stability analysis~\citep[Remark~VI.7]{longDistributionallyRobustPolicy2024}.

The proofs in this group instead establish deterministic conclusions in \textit{four ways}. First, worst-case bounds restrict estimation error within a fixed constant or set, such as an assumed model-error bound~\citep{sunHighPerformanceControlBearingless2016} or a parameter set computed under bounded noise~\citep{wangjianhongZonotopeParameterIdentification2019}. Second, sample-coverage conditions combine dense sample spacing with continuity constants so inequalities checked on finite samples hold between samples. Combining finite-sample accuracy with these constants establishes a deterministic error bound~\citep{marchiSafetyStabilityGuarantees2022,nadaliTransferSafetyControllers2024} or Lyapunov decrease condition~\citep[Lemma~VI.4]{longDistributionallyRobustPolicy2024} across the domain. Third, post-training verification checks the required inequality across the operating domain, for example on a state-space grid with Lipschitz margins~\citep{sunLearningCertifiedControl2021}. Fourth, runtime input constraints restrict the control input at each step, even after randomized training. For example, input projection after training on randomly sampled states keeps states inside a robust invariant set~\citep{paulsonApproximateClosedLoopRobust2020}, and output saturation after genetic optimization maintains baseline tracking~\citep{vaskoTimeSuboptimalVariable2022}.

\emph{C. When guarantees are stochastic.} For 17 of the 21 stochastic guarantees (81.0\%, or 4.8\% of all 356), the probability depends at least partly on the sampled data, while for the other 4 (19.0\%), it depends only on system noise. Of those 17 data-driven stochastic guarantees, 11 (64.7\%) apply only to individual components, certificates, or predictions, and only 6 (35.3\%, across two publications~\citep{fengAdaptiveShieldingParametric2025,longDistributionallyRobustPolicy2024}) apply to the closed-loop system.

The six closed-loop guarantees differ in how their proofs account for uncertainty over time. In two cases, a runtime shield allocates a risk budget across inference updates within each episode~\citep{fengAdaptiveShieldingParametric2025}. The other four use a Lyapunov argument over a confidence set of probability distributions~\citep{longDistributionallyRobustPolicy2024}. The remaining 11 guarantees bound only individual components, certificates, or predictions (e.g., Q-learning error~\citep{carmonaMODELFREEMEANFIELDREINFORCEMENT2023}, trajectory scores~\citep{sunLearningCertifiedControl2021}, or Gaussian process prediction intervals~\citep{ostafewRobustConstrainedLearningbased2016}).

\subsection{G3. Most stability guarantees under online updates establish a weaker form of stability}

When a learned component uses an online parameter-update rule, most stability guarantees establish a weaker form of stability. Unlike asymptotic convergence to zero error, these guarantees establish only a finite bound, such as bounded signals or uniform ultimate boundedness (i.e., closed-loop errors reach and stay within a bounded neighborhood after a finite time). Since parameters are updated online from system signals, one might expect closed-loop errors to converge to zero. However, most proofs include bounded approximation error in the learned component, which parameter updates alone do not remove. Therefore, convergence to zero error generally requires stronger assumptions.

\emph{Corpus evidence.} Across the 356 guarantees, 47 stability guarantees (13.2\%) apply to a learned component with an online parameter-update rule. Of these 47 guarantees, 33 (70.2\%) establish only a finite bound, 6 (12.8\%) include convergence to zero error, and 8 (17.0\%) establish other stability properties.

\emph{Interpretation.} We group these 33 finite-bound guarantees into \textit{two cases}: convergence of closed-loop errors to a bounded neighborhood and boundedness of closed-loop signals. In the first case, online parameter updates do not necessarily eliminate approximation error. When approximating an unknown function on a compact set, a learned component leaves a bounded approximation error even at optimal approximation parameters. This error remains in the closed-loop dynamics, so the Lyapunov function is no longer guaranteed to decrease near zero. Examples include uniform ultimate boundedness~\citep{somersOnlineAcceleratedDatadriven2024,yangSelflearningRobustOptimal2018,jabbariaslAdaptiveNeuralNetwork2017}, convergence within a prescribed performance envelope~\citep{elhakiNeuralNetworkbasedTarget2018}, and practical finite-time stability in mean square~\citep{zhangObserverbasedFinitetimeControl2021}. In the second case, the guarantees establish only that closed-loop signals do not diverge over time. During online updates, weight estimates need not converge to fixed values and can drift, while control inputs and reference-tracking states do not target zero. For example, these guarantees bound weight estimates under parameter projection~\citep{shojaeik.AdaptiveNeuralNetwork2021,chengNeuralNetworksControlHover2020}, control inputs under input saturation~\citep{jabbariaslAdaptiveNeuralNetwork2017}, or closed-loop trajectories through a bounded Lyapunov function~\citep{gaol.AdaptiveNeuralOutput2016,bossoOnPolicyDataDrivenLinear2025}. In both cases, the stability guarantee establishes a finite bound without driving closed-loop error to zero.

Only 6 of the 47 stability guarantees establish a stronger form of stability (i.e., convergence to zero error), and 4 of those 6 require \textit{two forms} of stronger assumptions. First, some proofs require the approximation error to have finite energy~\citep{el-sousyAdaptiveNonlinearDisturbance2018} or the square root of a positive function in the control law to be integrable over $[0,\infty)$~\citep{cheCooperativeTrackingControl2024}. In both cases, the tracking error converges to zero. Second, other guarantees exclude approximation error from the analyzed dynamics, either because higher-order Taylor terms are dropped~\citep{hayatModelIdentificationRobot2016} or because error-free sliding-surface dynamics are analyzed~\citep{rezaeihosseinabadiDesignFixedtimeMultilayer2025}. With approximation error excluded, Lyapunov decrease is no longer blocked near zero. Without these stronger assumptions, the remaining 2 guarantees state asymptotic convergence to zero error even though an uncancelled error term remains in the Lyapunov derivative~\citep{liCooperativeControlDualManipulator2023,zhanNovelCollisionFreeDetumbling2022}.

%% file: sections/5_assumptions.tex
\section{Assumptions (RQ2)}
\label{sec:assumptions}

Across our 60-publication corpus, the 369 supports depend on 1,072 assumptions. In Table~\ref{tab:assumption-taxonomy}, we classify these 1,072 assumptions across 14 object categories and 9 kinds of conditions. Each assumption receives every applicable label. Across five object categories, 611 of the 1,072 assumptions (57.0\%) constrain designed objects (controllers, certificates, estimators, objectives, and procedures). Among the remaining objects, the plant (21.4\%) and closed-loop signals (13.6\%) are the largest categories, while magnitude, sign, and comparison (51.2\%) and form and structure (47.1\%) are the two most common kinds of conditions. Below, we examine \textit{three recurring patterns} across assumptions on designed objects, the plant, and data (A1--A3).

\begin{table}[!tbp]
\caption{Taxonomy and distribution of the 1,072 assumptions across 60 publications.}
\label{tab:assumption-taxonomy}
\scriptsize
\setlength{\tabcolsep}{3.4pt}
\renewcommand{\arraystretch}{1.00}
\begin{tabularx}{\linewidth}{@{}>{\raggedright\arraybackslash}p{1.12cm} >{\raggedright\arraybackslash}p{1.96cm} >{\hsize=1.24\hsize\linewidth=\hsize\raggedright\arraybackslash}X >{\hsize=0.76\hsize\linewidth=\hsize\raggedright\arraybackslash}X r r@{}}
\toprule
\textbf{Dimension} & \textbf{Category} & \textbf{Definition} & \textbf{Examples} & \textbf{Count} & \textbf{\%} \\
\midrule
Object & Controller and policy & Control or planning laws, gains, parameter-update rules, projection sets, and approximation errors & Gain $k > k^{\star}$, Lipschitz policy $\pi$, known delay $\tau$ & 325 & 30.3 \\
\addlinespace[0.6pt]
 & Plant & Physical process or transition dynamics, plant parameters, unmodeled terms, and relative degree & Control-affine dynamics, bounded inertia, relative degree $r$ & 229 & 21.4 \\
\addlinespace[0.6pt]
 & Closed-loop signals and initial conditions & System states, applied inputs, outputs, state estimates, signal errors, initial values, and histories & $x_0 \in X_0$, $e(0)$ in funnel, continuous delay history & 146 & 13.6 \\
\addlinespace[0.6pt]
 & Certificate and analysis witness & Lyapunov, barrier, or storage functions, contraction metrics, state enclosures, and auxiliary bounds & $C^1$ Lyapunov $V$, polynomial barrier, enclosure $\subseteq S$ & 112 & 10.4 \\
\addlinespace[0.6pt]
 & Estimator and predictor & Observers, filters, identifiers, or predictors as mappings or update rules, and their parameters & Hurwitz observer error matrix, weight set $\Theta$, known covariance $R$ & 89 & 8.3 \\
\addlinespace[0.6pt]
 & Objective and value & Cost, reward, value, or $Q$-functions, together with their weights, critics, and approximation errors & Matrix $Q \succ 0$, discount $\gamma \in (0,1)$, bounded critic error & 75 & 7.0 \\
\addlinespace[0.6pt]
 & Procedure and problem & Optimization, learning, or verification problems and procedures, hyperparameters, and stopping rules & Initial MPC feasibility, stopping tolerance $\varepsilon$, simulator access & 72 & 6.7 \\
\addlinespace[0.6pt]
 & Exogenous inputs & External disturbances, process or measurement noise, and reference or command signals & $\lVert w(t)\rVert \le \bar{w}$, Gaussian noise, smooth reference $r(t)$ & 62 & 5.8 \\
\addlinespace[0.6pt]
 & Specification sets and envelopes & Safe, target, or constraint sets and prescribed performance envelopes defining the task & Compact safe set $S$, positive funnel width $\eta_u - \eta_l > 0$ & 44 & 4.1 \\
\addlinespace[0.6pt]
 & Data and sampling & Stored datasets, sampling processes, state-space sample spacing, and regressor excitation & i.i.d.\ draws, grid spacing $\le \delta$, persistent excitation & 40 & 3.7 \\
\addlinespace[0.6pt]
 & Sensing and communication & Output measurement maps, communication graphs, transmission channels, and event-trigger rules & Measured full state, connected graph, dwell time $> 0$ & 29 & 2.7 \\
\addlinespace[0.6pt]
 & Closed-loop system & Combined dynamics of the plant and feedback components, including nominal or linearized loops & Stable nominal closed loop, Hurwitz closed-loop Jacobian & 27 & 2.5 \\
\addlinespace[0.6pt]
 & Actuation & Actuator dynamics, input channels, effectiveness matrices, saturation maps, and input delays & Saturation level $u_{\max}$, invertible thruster matrix, input delay $\le \bar{\tau}$ & 26 & 2.4 \\
\addlinespace[0.6pt]
 & Environment and other agents & Contact mechanics, obstacles, exosystems, or other agents modeled as external systems or regions & Passive contact model, leader dynamics, circular obstacles & 25 & 2.3 \\
\midrule
Kind of condition & Magnitude, sign, and comparison & Norm or value bounds, sign or definiteness constraints, ordering inequalities, and finite moments & $\lVert w\rVert \le \bar{w}$, matrix $P \succ 0$, gain $k > k^{\star}$ & 549 & 51.2 \\
\addlinespace[0.6pt]
 & Form and structure & Prescribed functional equations, parameterizations, probability laws, graph topologies, or update rules & Control-affine ODE, Gaussian law, neural parameterization & 505 & 47.1 \\
\addlinespace[0.6pt]
 & Domain membership and inclusion & Pointwise or trajectory-wise confinement to a stated set, or subset containment between sets & $x_0 \in X_0$, $\theta^{\star} \in \Theta$, enclosure $\subseteq S$ & 102 & 9.5 \\
\addlinespace[0.6pt]
 & Regularity & Continuity, differentiability, Lipschitz bounds, or bounded variation on a stated domain & Locally Lipschitz map, $C^n$ reference, piecewise continuity & 98 & 9.1 \\
\addlinespace[0.6pt]
 & Information availability & Runtime measurement, known model terms or bounds, or dataset access required as inputs & Measured full state, known delay bound $\bar{\tau}$, simulator access & 79 & 7.4 \\
\addlinespace[0.6pt]
 & Set geometry & Compactness, closedness, convexity, connectedness, or nonempty-interior requirements & Compact domain $D_c$, convex projection set, $0 \in \operatorname{int}(S)$ & 43 & 4.0 \\
\addlinespace[0.6pt]
 & Rank and invertibility & Linear independence, matrix nonsingularity, full row or column span, injectivity, or bijectivity & Nonsingular $M(q)$, $\operatorname{rank}(G) = m$, bijective map & 43 & 4.0 \\
\addlinespace[0.6pt]
 & Existence and solvability & Nonemptiness of a set or solution class, feasibility, controllability, termination, or completeness & Existence of $V(x)$, initial MPC feasibility, controllable $(A,b)$ & 39 & 3.6 \\
\addlinespace[0.6pt]
 & Stability and limiting behavior & Asymptotic decay, bounded response, passivity, or Hurwitz or minimum-phase poles and zeros & Hurwitz matrix, minimum-phase zeros, passive contact & 29 & 2.7 \\
\bottomrule
\end{tabularx}
\end{table}

\subsection{A1. Assumptions on designed objects either hold by construction or limit applicability}

Most assumptions in our corpus constrain designed objects, such as controllers, policies, estimators, and certificates. Some of these assumptions hold \textit{by construction} because the design fixes the object's structure and parameter values. Others impose \textit{applicability conditions} because they also depend on system bounds, available signals, or runtime trajectories.

\emph{Corpus evidence.} Across the 1,072 assumptions, 611 assumptions (57.0\%) constrain designed objects. Of these 611 assumptions, 316 (51.7\%) hold by construction, and 295 (48.3\%) impose applicability conditions.

\emph{Interpretation.} We group the 316 assumptions that hold by construction into \textit{two forms}: structural definitions and system-independent parameter bounds. First, structural assumptions fix the functional form of a designed object, such as estimator equations~\citep{xuRobustAdaptiveDynamic2025}, projection objectives~\citep{paulsonApproximateClosedLoopRobust2020}, and neural certificate architectures~\citep{longDistributionallyRobustPolicy2024}. Second, parameter assumptions constrain design parameters without referencing unknown system quantities, such as positive-definite gain matrices~\citep{elhakiObserverBasedAdaptiveRobust2025} and bounded discount factors~\citep{carmonaMODELFREEMEANFIELDREINFORCEMENT2023}. Once these structures and parameters are chosen before deployment, all 316 assumptions hold regardless of the underlying system.

The remaining 295 assumptions connect the designed object to the system, and we group nearly all of them into \textit{four forms} of applicability conditions. First, parameter conditions can depend on unknown system bounds, such as feedback gains exceeding approximation-error bounds~\citep{jabbariaslAdaptiveNeuralNetwork2017,chenAdaptiveRBFPIDSMCControl2021} and acceptance thresholds set from system Lipschitz constants~\citep{nadaliTransferSafetyControllers2024}. Second, information-availability conditions require external system information as an input, such as measured signals~\citep{xuRobustAdaptiveDynamic2025,bossoOnPolicyDataDrivenLinear2025} and known nominal dynamics~\citep{somersOnlineAcceleratedDatadriven2024}. Third, certificate conditions require a candidate certificate to satisfy its inequality across the operating domain, which calls for validation beyond choosing an architecture, such as reachable-set verification~\citep{kargStabilityFeasibilityNeural2020} or zero Lyapunov training loss~\citep{longDistributionallyRobustPolicy2024}. Fourth, trajectory conditions require system trajectories to remain within a valid operating regime, which depends on feasible initial states at deployment~\citep{didierAdaptiveModelPredictive2021,rezaeihosseinabadiDesignFixedtimeMultilayer2025} and persistent excitation during online learning~\citep{somersOnlineAcceleratedDatadriven2024,bossoOnPolicyDataDrivenLinear2025}.

\subsection{A2. Learning from data rarely eliminates plant assumptions}

In data-driven CPS, learned components (e.g., controllers, policies, value functions, and dynamics models) can often be implemented without known plant dynamics. However, a closed-loop proof usually connects those learned components to how plant states evolve. As a result, most proofs constrain the plant either by specifying its mathematical structure or by imposing non-structural conditions (e.g., magnitude bounds, Lipschitz continuity, and invertibility).

\emph{Corpus evidence.} In our 1,072-assumption corpus, 229 assumptions (21.4\%) constrain the plant, appearing across 56 of 60 publications (93.3\%) and 127 of 174 system guarantees (73.0\%). Of these 229 plant assumptions, 124 (54.1\%) are structural and 105 (45.9\%) are non-structural. Of the 174 system guarantees, 107 (61.5\%) depend directly on at least one structural plant assumption.

\emph{Interpretation.} We group these 229 plant assumptions into \textit{structural} and \textit{non-structural} conditions that connect learned components to state evolution. First, under the 124 structural assumptions, plant dynamics follow a specified mathematical form. In most cases, state evolution belongs to a standard model class, such as control-affine dynamics~\citep{somersOnlineAcceleratedDatadriven2024,sunLearningCertifiedControl2021}, Euler-Lagrange mechanics~\citep{elhakiObserverBasedAdaptiveRobust2025}, and Markov decision processes~\citep{carmonaMODELFREEMEANFIELDREINFORCEMENT2023}. In the remaining cases, unknown plant terms are parameterized through parameter and approximation errors, such as linear-in-parameter terms~\citep{obuzAdaptiveControlClass2024,didierAdaptiveModelPredictive2021} and neural basis decompositions~\citep{jabbariaslAdaptiveNeuralNetwork2017,maiIntelligentControlProsthetic2016}. Second, under the 105 non-structural assumptions, plant dynamics satisfy magnitude bounds, Lipschitz continuity, or invertibility. For magnitude bounds, uncertain forces~\citep{xuRobustAdaptiveDynamic2025,fengAdaptiveShieldingParametric2025} and plant matrices~\citep{somersOnlineAcceleratedDatadriven2024} remain bounded to limit worst-case state changes. Under Lipschitz conditions, transition maps~\citep{nadaliTransferSafetyControllers2024,carmonaMODELFREEMEANFIELDREINFORCEMENT2023} and vector fields~\citep{longDistributionallyRobustPolicy2024,sunLearningCertifiedControl2021} have bounded variation so checks at sampled states hold across continuous domains. For invertibility, full-rank input matrices~\citep{somersOnlineAcceleratedDatadriven2024} or invertible inertia matrices~\citep{rezaeihosseinabadiDesignFixedtimeMultilayer2025,liRobustAdaptiveNeural2022} allow input and coordinate maps to be inverted.

Even in model-free settings, where implementation proceeds without known plant dynamics, guarantees in our corpus depend on plant assumptions in \textit{two ways}. First, an algorithm uses observed signals alone while the associated proof restricts the plant to a structured model class. Even without known plant dynamics, deriving error dynamics and value bounds requires assumptions such as known relative degree~\citep{bergerLearningbasedFunnelMPCOutputconstrained2020}, homogeneous linear dynamics~\citep{liReinforcementLearningBased2023}, and Markov decision processes~\citep{carmonaMODELFREEMEANFIELDREINFORCEMENT2023}. Second, a model-free policy operates on top of a model-based control layer. Here, only the high-level policy is model-free, while the guarantee depends on the plant model used for model predictive control~\citep{al-sharmanSelfLearnedAutonomousDriving2023} or analytical damping control~\citep{liMechanismAnalysisRealtime2021}.

\subsection{A3. Most data assumptions cannot be validated from the dataset alone}

Validating most data assumptions in our corpus requires information about the operating domain or the data-generating process. For example, engineers need to know how the data were collected to check whether the samples were drawn independently. (In contrast, they can determine whether a data matrix has full rank from its entries alone.)

\emph{Corpus evidence.} Out of the 1,072 assumptions in our corpus, 40 (3.7\%) constrain the data. Only 7 of these 40 assumptions (17.5\%) can be validated on the dataset alone, while validating the other 33 (82.5\%) requires information beyond the dataset.

\emph{Interpretation.} These 7 assumptions take \textit{two forms}: matrix-rank conditions and sample bounds. First, matrix-rank assumptions require an offline data matrix to have full rank so unknown parameters are identifiable without online excitation, such as full-rank trajectory matrices~\citep{huangOptimalRobotEnvironmentInteraction2021} and linearly independent historical regressors~\citep{yangSelflearningRobustOptimal2018}. Second, sample-bound assumptions require the stored samples to remain nonempty and bounded so empirical losses and error terms stay finite, as in nonempty training sets~\citep{nadaliTransferSafetyControllers2024} and norm bounds on stored regressors~\citep{obuzAdaptiveControlClass2024}. Both checks use only the values and metadata in the dataset.

Validating the remaining 33 data assumptions requires domain or process information absent from the sample values, and we group nearly all of them into \textit{four forms}. First, some state-space discretization assumptions require each state in the operating domain to lie within a specified distance of at least one sample point. Checking the required spacing can involve system Lipschitz constants and the geometry of the operating domain, as in sample-spacing thresholds computed from Lipschitz constants~\citep{longDistributionallyRobustPolicy2024,schlaginhaufenLearningStableDeep2021} and state-space grids over compact sets~\citep{nadaliTransferSafetyControllers2024,marchiSafetyStabilityGuarantees2022,sunLearningCertifiedControl2021}. Second, data-collection assumptions require the procedure that produced the dataset to satisfy feasibility or buffer rules. Since a dataset stores only the resulting sample values, engineers need records of how the data were collected to check, for example, whether the MPC solver found a feasible solution~\citep{didierAdaptiveModelPredictive2021} or whether the oldest sample was removed from the buffer~\citep{ostafewRobustConstrainedLearningbased2016}. Third, distributional assumptions require samples to follow a probability distribution so finite-sample bounds hold for unseen draws. Since a single dataset is compatible with many distributions, validation requires knowing how samples are drawn, as in independent and identically distributed draws~\citep{fengAdaptiveShieldingParametric2025,sunLearningCertifiedControl2021} and probabilistic state-action exploration~\citep{carmonaMODELFREEMEANFIELDREINFORCEMENT2023}. Fourth, persistent-excitation assumptions require regressor Gramians over sliding time windows to remain positive-definite at all future steps so online parameter updates reduce estimation error. Unlike a rank condition on an offline data matrix~\citep{obuzAdaptiveControlClass2024}, persistent excitation must hold beyond the time period covered by the dataset~\citep{somersOnlineAcceleratedDatadriven2024,bossoOnPolicyDataDrivenLinear2025}.

%% file: sections/6_comparison.tex
\section{Links Between Assumptions and Guarantees (RQ3)}
\label{sec:comparison}

\begin{figure}[!bp]
  \centering
  \includegraphics[width=0.94\linewidth]{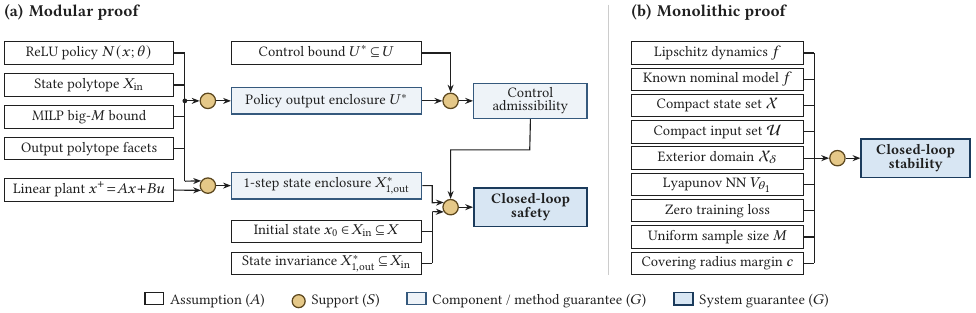}
  \caption{Examples of modular and monolithic proofs ($A \to S \to G$) in our corpus. (a)~In Lemma~1 of Karg and Lucia~\cite{kargStabilityFeasibilityNeural2020}, a modular proof establishes three intermediate guarantees, so closed-loop safety depends on only two direct assumptions. (b)~In Lemma~VI.4 of Long et al.~\cite{longDistributionallyRobustPolicy2024}, a monolithic proof establishes closed-loop stability through one support that depends on nine direct assumptions.}
  \Description{Two-panel directed graph separated by a vertical line comparing assumption-support-guarantee links in two surveyed publications. Panel (a) shows Karg and Lucia's modular safety proof with eight assumptions across four supports and four guarantees: four shared assumptions feed both the policy-output-enclosure method guarantee (4 direct assumptions) and, with linear plant dynamics, the one-step state-enclosure method guarantee (5 direct assumptions). The policy output enclosure and a control-bound assumption feed a control-admissibility component guarantee (1 direct assumption). Arrows from the one-step state-enclosure and control-admissibility guarantees combine with two direct assumptions on the initial state and state invariance to establish closed-loop safety. Panel (b) shows Long et al.'s monolithic stability proof where nine direct assumptions feed one support to establish closed-loop stability.}
  \label{fig:link-structures}
\end{figure}

Across our 60-publication corpus, we extracted 1,898 links ($A \to S \to G$). As defined in Section~\ref{sec:guarantee-definition}, we linked each support only to its \textit{direct assumptions}, which are the assumptions invoked by that support itself (arrows from assumption boxes to support circles in Figure~\ref{fig:link-structures}). A support can also depend on an earlier guarantee (arrows from guarantee boxes to support circles in Figure~\ref{fig:link-structures}a) without invoking the assumptions of that guarantee. In that case, the support depends on those assumptions only indirectly. Under this definition, 297 of the 369 supports (80.5\%) depend on two or more assumptions, and 488 of the 1,072 assumptions (45.5\%) are shared across two or more supports (Figure~\ref{fig:link-structures}). Below, we examine \textit{three recurring patterns} in these links: direct assumptions on learned components, assumption counts reflecting proof organization, and assumption sharing across properties (L1--L3).

\subsection{L1. Closed-loop proofs frequently rely on direct assumptions about learned components}

Modular proofs first establish a guarantee for a learned component, such as an error bound or policy output enclosure, before proving the system guarantee (Figure~\ref{fig:link-structures}a shows an example). However, offline training does not automatically produce such a guarantee, and under online parameter updates, component weights and system states evolve together. Among the guarantees that depend on properties of learned components, most use at least one direct assumption about those properties (Figure~\ref{fig:link-structures}b), while fewer build on an earlier guarantee for a learned component.

\emph{Corpus evidence.} Across the 356 guarantees, 69 system guarantees and 10 method guarantees (79 in total, or 22.2\%) depend on a property of a learned component. Of these 79 guarantees, 46 (58.2\%) rely on direct assumptions about learned components without an earlier guarantee for any of them, while 33 (41.8\%) build on such a guarantee. Since 17 of those 33 also rely on direct assumptions about learned components, 63 of the 79 guarantees (79.7\%) depend on at least one such assumption.

\emph{Interpretation.} We group these 63 guarantees into \textit{three settings} where proofs make direct assumptions on a learned component. First, when parameters are updated online, parameter estimates and system states evolve together and cannot be bounded in an earlier lemma. Instead, the unknown function is assumed to admit a bounded-error approximation on a compact set. Under that assumption, closed-loop and parameter errors are analyzed together in one Lyapunov proof, as in actor-critic policies~\citep{elhakiObserverBasedAdaptiveRobust2025,somersOnlineAcceleratedDatadriven2024} and neural dynamics estimators~\citep{elhakiNeuralNetworkbasedTarget2018,maiIntelligentControlProsthetic2016}. Since that error bound is not measured from data and adds to unknown disturbance and weight bounds, these proofs establish boundedness without a numerical tolerance. Second, when a component is trained offline, minimizing empirical loss on a finite training set may not establish all the properties required by the closed-loop proof. The proof may instead assume these properties, such as stability of the nominal policy~\citep{kimImprovingRobustnessReinforcement2019}, zero certificate training loss~\citep{longDistributionallyRobustPolicy2024,schlaginhaufenLearningStableDeep2021}, or stabilizability of the predictor's linearization~\citep{xiaoBuildingThermalModeling2023}. Third, when constraints are enforced at runtime, the control input or parameter set is restricted at each step regardless of learning error. The proof assumes this restricted property without an earlier guarantee for the unconstrained learned component, as in invariant-set projection~\citep{paulsonApproximateClosedLoopRobust2020}, output clipping and saturation~\citep{wangRobustIncrementalLearning2025,vaskoTimeSuboptimalVariable2022}, and updates to data-consistent parameter sets~\citep{didierAdaptiveModelPredictive2021}.

Of the 79 guarantees, 33 build on an earlier guarantee for a learned component. That component can be analyzed before the closed-loop system in \textit{three cases}. First, when a component's weights are fixed before deployment, its output error can be bounded across the operating domain, as in uniform error bounds~\citep{marchiSafetyStabilityGuarantees2022,nadaliTransferSafetyControllers2024} and interval enclosures~\citep{jafarpourIntervalReachabilityNonlinear2023}. Closed-loop proofs of stability, safety, and reachability then build on that bound. Second, when a property holds by construction from the component's architecture, that property holds for every input regardless of the learned weights, as in differentiability of a neural network~\citep{xiaoBuildingThermalModeling2023}, input-constraint satisfaction~\citep{kargStabilityFeasibilityNeural2020}, and control-barrier satisfaction~\citep{xiaoABNetAdaptiveExplicitBarrier2025,brunkeBarrierBayesianLinear2022}. Third, when predictors, estimators, and reference generators evolve independently of the controller, their error can be bounded first and applied in the tracking proof, as in predictor convergence~\citep{chengNeuralNetworksControlHover2020}, reference-estimator convergence~\citep{cheCooperativeTrackingControl2024}, and reference-trajectory bounds~\citep{maiIntelligentControlProsthetic2016}. Even when an earlier guarantee establishes a property of a learned component, the system or method proof may directly assume a property of the same or another learned component. Among these 33 guarantees, 15 of the 27 system guarantees and 2 of the 6 method guarantees also depend on such direct assumptions. For example, a learned predictor is differentiable by construction, while the proof assumes that its linearization is stabilizable in the feasible region~\citep{xiaoBuildingThermalModeling2023}.

\subsection{L2. A guarantee's assumption count reflects its proof organization, not restriction strength}

The number of direct assumptions per guarantee depends partly on how the proof is organized. A \textit{modular proof} establishes intermediate guarantees (e.g., for estimators, filters, reachable sets, or invariant sets) before building on those results to prove the system guarantee. A \textit{monolithic proof} analyzes multiple components and the closed-loop dynamics together in a single argument, such as when parameter estimates and system states evolve together under online updates or when a theorem combines learned components, certificates or observers, and plant dynamics without intermediate lemmas. Analyzing these components together concentrates direct assumptions onto a single guarantee.

\begin{figure}[!htbp]
  \centering
  \includegraphics[width=\linewidth]{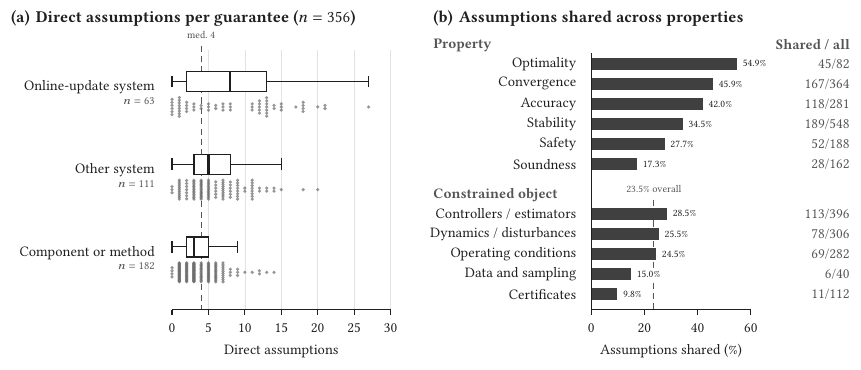}
  \caption{Direct assumptions per guarantee and sharing of assumptions across properties. (a)~Distribution across system guarantees (with and without online updates) and component or method guarantees, up to 27 in a composite Lyapunov proof~\cite{xuRobustAdaptiveDynamic2025}. (b)~Assumptions shared across different properties within a publication.}
  \Description{Two-panel quantitative chart. Panel (a) shows horizontal boxplots and all 356 individual guarantee counts on a 0 to 30 linear axis with a dashed corpus median at 4: online-update system (n=63, median 8, max 27), other system (n=111, median 5, max 20), and component or method (n=182, median 3, max 14). Panel (b) shows horizontal bars for percentage of assumptions shared across properties: Optimality 54.9 percent (45/82), Convergence 45.9 percent (167/364), Accuracy 42.0 percent (118/281), Stability 34.5 percent (189/548), Safety 27.7 percent (52/188), Soundness 17.3 percent (28/162), and by constrained object with a dashed corpus baseline at 23.5 percent: Controllers or estimators 28.5 percent (113/396), Dynamics or disturbances 25.5 percent (78/306), Operating conditions 24.5 percent (69/282), Data and sampling 15.0 percent (6/40), and Certificates 9.8 percent (11/112).}
  \label{fig:links-and-sharing}
\end{figure}

\emph{Corpus evidence.} Across our 356 guarantees, each guarantee links directly to between 0 and 27 assumptions (1 to 27 across the 343 guarantees with a direct link), with a corpus median of 4 direct assumptions (Figure~\ref{fig:links-and-sharing}a). System guarantees with online parameter updates (63 of 356, 17.7\%) have a median of 8 direct assumptions, while other system guarantees (111, 31.2\%) have a median of 5 and reach up to 20. The remaining 182 component and method guarantees (51.1\%) have a median of 3 direct assumptions.

\emph{Interpretation.} We identify \textit{two settings} in which a single guarantee depends on many assumptions because the proof analyzes learning and system dynamics together. First, when parameters are updated online, several coupled components (e.g., controllers, parameter estimators, and filters) are often analyzed in a single stability proof. Since those components interact in the closed-loop dynamics, assumptions from each component (such as approximation-error bounds and gain conditions) are combined into one guarantee. This pattern appears in composite Lyapunov proofs uniting tracking control, online estimation, and command filtering~\citep{xuRobustAdaptiveDynamic2025,liRobustAdaptiveNeural2022}. Second, even without online parameter updates, a system guarantee depends on many assumptions when component verification and closed-loop control are combined in a monolithic proof without intermediate guarantees. For instance, proving closed-loop stability from sampled certificate data combines assumptions on plant regularity, known nominal model, certificate structure, zero training loss, and sample coverage into one guarantee (Figure~\ref{fig:link-structures}b)~\citep{longDistributionallyRobustPolicy2024}. Similarly, pairing a nominal learned policy with a disturbance observer in one proof combines assumptions on nominal stability, observer design, and uncertainty bounds~\citep{kimImprovingRobustnessReinforcement2019}.

When a modular analysis establishes separate guarantees for these components, each guarantee lists fewer direct assumptions. Component guarantees state only the conditions for one isolated part, such as command filters~\citep{xuRobustAdaptiveDynamic2025} and actuator sub-loops~\citep{jabbariaslAdaptiveNeuralNetwork2017}. System guarantees built on pre-verified state sets also state only the remaining conditions for the final closed-loop step (Figure~\ref{fig:link-structures}a)~\citep{kargStabilityFeasibilityNeural2020,paulsonApproximateClosedLoopRobust2020}. A modular proof can therefore reduce the number of direct assumptions without relaxing the conditions required for the system guarantee.

\subsection{L3. Closely related properties share assumptions about the system and its components}

When a publication establishes multiple properties (e.g., stability, safety, accuracy, convergence, optimality, and soundness), its proofs often build on a shared problem formulation. This formulation specifies how controllers and estimators are structured, how system states evolve under disturbances, and what operating conditions hold. However, the extent of assumption sharing depends on how similar the proof methods are. Closely related properties often share assumptions on the system and its components, whereas assumptions on certificates and data are rarely shared.

\emph{Corpus evidence.} Across the 1,072 assumptions, 252 assumptions (23.5\%, across 47 of 60 publications, or 78.3\%) are shared across different properties within a publication (Figure~\ref{fig:links-and-sharing}b). Among the six properties shown in the figure, assumptions linked to optimality (45 of 82, 54.9\%), convergence (167 of 364, 45.9\%), and accuracy (118 of 281, 42.0\%) guarantees are shared most often, followed by stability (189 of 548, 34.5\%). Sharing is much lower for safety (52 of 188, 27.7\%) and soundness (28 of 162, 17.3\%) guarantees. Of the 252 shared assumptions, 233 (92.5\%) constrain controllers and estimators (113 of 396, 28.5\%), system dynamics and disturbances (78 of 306, 25.5\%), or operating conditions (69 of 282, 24.5\%). Only 11 of 112 certificate assumptions (9.8\%) and 6 of 40 data assumptions (15.0\%) are shared.

\emph{Interpretation.} We group these 233 shared assumptions into \textit{three overlapping categories} according to what they constrain. First, controller and estimator assumptions are shared across component bounds (e.g., reachability and accuracy) and closed-loop proofs that analyze the same structure and design parameters. Examples include neural architectures~\citep{somersOnlineAcceleratedDatadriven2024,kargStabilityFeasibilityNeural2020,chenAdaptiveRBFPIDSMCControl2021}, estimator equations~\citep{elhakiObserverBasedAdaptiveRobust2025,chengNeuralNetworksControlHover2020,gaol.AdaptiveNeuralOutput2016}, positive-definite gains~\citep{liRobustAdaptiveNeural2022,huangOptimalRobotEnvironmentInteraction2021,chengNeuralNetworksControlHover2020}, and Hurwitz filter polynomials~\citep{elhakiObserverBasedAdaptiveRobust2025,cheCooperativeTrackingControl2024,kimImprovingRobustnessReinforcement2019}. Second, system-dynamics and disturbance assumptions are shared across control, estimation, and verification proofs built on the same state equations, uncertainty bounds, and invertibility conditions. These assumptions include linear models~\citep{liReinforcementLearningBased2023,kargStabilityFeasibilityNeural2020,paulsonApproximateClosedLoopRobust2020}, control-affine dynamics~\citep{somersOnlineAcceleratedDatadriven2024,bergerLearningbasedFunnelMPCOutputconstrained2020,yangSelflearningRobustOptimal2018}, bounded disturbances~\citep{didierAdaptiveModelPredictive2021,paulsonApproximateClosedLoopRobust2020,kimImprovingRobustnessReinforcement2019}, and invertible system matrices~\citep{liCooperativeControlDualManipulator2023,huangOptimalRobotEnvironmentInteraction2021,el-sousyAdaptiveNonlinearDisturbance2018}. Third, operating-condition assumptions are shared when multiple guarantees require the same initialization, state constraints, and feedback signals. Examples include initial errors within funnels~\citep{elhakiObserverBasedAdaptiveRobust2025,liRobustAdaptiveNeural2022,bergerLearningbasedFunnelMPCOutputconstrained2020}, compact state sets~\citep{somersOnlineAcceleratedDatadriven2024,kimImprovingRobustnessReinforcement2019}, measurable states~\citep{elhakiObserverBasedAdaptiveRobust2025,zhanNovelCollisionFreeDetumbling2022,chenAdaptiveRBFPIDSMCControl2021}, and event-triggered transmission rules~\citep{cheCooperativeTrackingControl2024}.

Assumption sharing across properties depends on how closely the proof methods align. Stability, convergence, accuracy, and optimality guarantees often share error dynamics or value-function formulations within the same Lyapunov or Bellman analysis. In contrast, safety and soundness proofs frequently introduce specialized barrier sets, admissible control envelopes, or verifier encodings~\citep{fengAdaptiveShieldingParametric2025,jafarpourIntervalReachabilityNonlinear2023}. Certificate and data assumptions are also rarely shared across properties. Certificate assumptions usually state an inequality for one property, such as barrier inequalities for set invariance~\citep{xiaoABNetAdaptiveExplicitBarrier2025,zhaoNeuralBarrierCertificates2024} versus Lyapunov decrease conditions for stability~\citep{xuRobustAdaptiveDynamic2025,longDistributionallyRobustPolicy2024}. Data assumptions are usually needed only for certificate verification or parameter estimation, as in sample-spacing bounds for certificate soundness~\citep{schlaginhaufenLearningStableDeep2021,sunLearningCertifiedControl2021} and persistent-excitation conditions for parameter convergence~\citep{bossoOnPolicyDataDrivenLinear2025} or adaptive stability~\citep{somersOnlineAcceleratedDatadriven2024}.

%% file: sections/7_representation-requirements.tex
\section{Representation Requirements for Assumptions (RQ4)}
\label{sec:representation}

Engineers can formalize assumptions for the purposes of runtime monitoring, assumption synthesis, and assume-guarantee reasoning~\citep{cimattiAssumptionBasedRuntimeVerification2019,komuravelliAssumeGuaranteeAbstractionRefinement2012,benvenisteContractsSystemDesign2018}. At a fundamental level, specification languages for such formalization combine \emph{basic atomic predicates} over variables, functions, and sets using Boolean connectives. Some of these predicates are defined in background theories (e.g., real arithmetic or set theory), as in satisfiability modulo theories (SMT)~\citep{barrettSatisfiabilityModuloTheories2018}, polyhedral contracts~\citep{incerPactiAssumeGuaranteeContracts2025}, and the atomic formulas of signal temporal logic (STL)~\citep{malerMonitoringTemporalProperties2004} and differential dynamic logic~\citep{mitschModelPlexVerifiedRuntime2016,platzerDifferentialDynamicLogic2008}. Others remain uninterpreted (as black-box predicates) for properties such as compactness or invertibility. In our corpus, 859 of the 1,072 assumptions (80.1\%) can be expressed with basic atomic predicates and Boolean connectives alone, including arithmetic equations, magnitude bounds ($\lvert v\rvert \le v_{\max}$), set memberships ($u \in U$), and Lipschitz bounds. However, the remaining 213 assumptions (19.9\%) require constructs beyond basic atomic predicates. We group these constructs into \textit{four representation patterns} (R1--R4 in Table~\ref{tab:representation-requirements}) and examine each pattern, the language constructs needed to express it, and the extent to which existing specification languages support those constructs.

\begin{table}[tbp]
\caption{Assumption representation patterns across the 1,072 assumptions in our corpus.}
\label{tab:representation-requirements}
\scriptsize
\setlength{\tabcolsep}{3.6pt}
\renewcommand{\arraystretch}{1.14}
\begin{tabularx}{\linewidth}{@{}>{\raggedright\arraybackslash}p{2.75cm} >{\hsize=1.04\hsize\linewidth=\hsize\raggedright\arraybackslash}X >{\hsize=0.96\hsize\linewidth=\hsize\raggedright\arraybackslash}X r r@{}}
\toprule
\textbf{Pattern} & \textbf{Illustrative Forms} & \textbf{Required Language Constructs} & \textbf{Count} & \textbf{\%} \\
\midrule
Atomic predicates alone & Equations, norm bounds ($\lVert w\rVert \le \bar{w}$), set membership ($u \in U$), Lipschitz bounds & Atomic predicates (in background theories or uninterpreted) and connectives & 859 & 80.1 \\
\addlinespace[2pt]
Any of R1--R4 (union) & At least one representation pattern below (categories overlap) & Constructs beyond atomic predicates (R1--R4) & 213 & 19.9 \\
\midrule
\textbf{R1.} Object quantification & Vectors/matrices ($\exists u \in U$, $\exists P \succ 0$), functions/sets ($\exists V$, $\exists W$), $\exists V\,\forall x$ (6) versus $\forall x\,\exists u$ (10) & Quantifiers over vectors, functions, and sets with explicit $\forall/\exists$ ordering & 39 & 3.6 \\
\addlinespace[2pt]
\textbf{R2.} Temporal scopes for signals & Initial $x(0) \in C$ (46), window $[t_0, t_0+H]$, all $t \ge 0$, limit $\lim_{t\to\infty} e(t) = 0$ & Initial, bounded, unbounded, and limit operators on individual predicates & 72 & 6.7 \\
\addlinespace[2pt]
\textbf{R3.} Stochasticity: distributions, statistical dependence, and bounds & $Z_{1:n} \stackrel{\text{i.i.d.}}{\sim} P$, $W_k \perp X_{0:k-1}$, tail or moment bounds $\mathbb{P}(\cdot) \ge 1-\delta$, $\mathbb{E}[\cdot]$ & Probability distributions, statistical independence, probability and expectation bounds & 29 & 2.7 \\
\addlinespace[2pt]
\textbf{R4.} System topology and information flow & Exact delay $\tau(t) \to K_1$ versus bound $\bar{\tau} \to K_2$, measured signals, datasets & Interface declarations, architecture graphs, or analysis contracts distinguishing quantities from bounds & 79 & 7.4 \\
\bottomrule
\end{tabularx}
\end{table}

\subsection{R1. Object Quantification}

Object quantification constrains vectors, functions, or sets using universal (\(\forall\)) and existential (\(\exists\)) quantifiers. Universal conditions require a property to hold for all values of a variable (such as all state pairs in a Lipschitz bound), and such universal quantifiers are left implicit in the 859 basic-atomic-predicate assumptions, which we set aside for now. In contrast, existential conditions assert that an analysis object (e.g., a stabilizing controller, feasible input, or Lyapunov function) exists without giving its value or formula. In our corpus, 39 of the 1,072 assumptions (3.6\%) across 17 of the 60 publications (28.3\%) state such object-existence and solvability conditions, using existential quantification alone or in combination with universal quantifiers.

These 39 assumptions quantify over \textit{two domains}: finite-dimensional vectors, matrices, or discrete elements, and infinite-dimensional functions, policies, or sets. First, some assumptions assert the existence of vectors, matrices, or discrete transitions, such as elements in safe or parameter sets~\citep{marchiSafetyStabilityGuarantees2022,didierAdaptiveModelPredictive2021}, admissible inputs or feasible MPC input sequences~\citep{paulsonApproximateClosedLoopRobust2020,zhengHybridPhysicsLearningModel2024}, or positive-definite matrices solving Lyapunov and Riccati equations~\citep{doSlidingModeLearning2016,bossoOnPolicyDataDrivenLinear2025}. Second, others assert the existence of functions, policies, or sets, such as differentiable value functions solving Hamilton-Jacobi-Bellman equations~\citep{yangSelflearningRobustOptimal2018}, stabilizing controllers or observer maps~\citep{nadaliTransferSafetyControllers2024,didierAdaptiveModelPredictive2021,marchiSafetyStabilityGuarantees2022}, or invariant sublevel and winning sets~\citep{somersOnlineAcceleratedDatadriven2024,neiderLearningbasedSynthesisSafety2019}.

Across both domains, 16 of the 39 assumptions (41.0\%) explicitly combine existential (\(\exists\)) and universal (\(\forall\)) quantifiers. Quantifier alternation order determines whether a single object applies across a set or varies by element --- a standard topic in formal reasoning~\citep{borgerClassicalDecisionProblem1997}. In 6 of those 16 assumptions (37.5\%), one object satisfies the condition for the whole set (\(\exists\forall\)), such as one Lyapunov function for all states~\citep{somersOnlineAcceleratedDatadriven2024,yangSelflearningRobustOptimal2018}. In the other 10 (62.5\%), the object may vary for each element (\(\forall\exists\)), such as an input for each state~\citep{fengAdaptiveShieldingParametric2025} or a transition from each game vertex~\citep{neiderLearningbasedSynthesisSafety2019}. As an illustration, robust control invariance requires that for every state \(x\) in a safe set \(C\), there exists an input \(u \in U\) that keeps the next state in \(C\) for all disturbances~\citep{paulsonApproximateClosedLoopRobust2020}. With the state and input quantifiers reversed (\(\exists u\,\forall x\)), one constant input \(u \in U\) would have to keep the next state in \(C\) from every \(x \in C\). In this invariance condition, quantifying over all disturbances adds a third quantifier (\(\forall\exists\forall\)), a pattern that also appears in robust MPC~\citep{didierAdaptiveModelPredictive2021}. However, none of the 39 assumptions use \(\exists\forall\exists\) alternation, and none nest more than three alternating quantifiers. Beyond \(\forall\) and \(\exists\), our corpus also contains no counting quantifiers (such as ``at least two'' or ``at most ten'' objects); instead, assumptions restrict set sizes through inequalities on integer variables, such as a minimum dataset size~\citep{longDistributionallyRobustPolicy2024} or a maximum buffer size~\citep{ostafewRobustConstrainedLearningbased2016}.

Expressing these assumptions requires quantifiers over vectors, functions, and sets with explicit quantifier ordering. When vectors and matrices have fixed dimensions, their entries reduce to scalar variables. On scalar variables, alternating quantifiers (\(\exists\forall\), \(\forall\exists\), and \(\forall\exists\forall\)) require only first-order quantification, which both SMT~\citep{barrettSatisfiabilityModuloTheories2018} and differential dynamic logic in KeYmaera~X~\citep{fultonKeYmaeraAxiomaticTactical2015} support. In contrast, quantifying over symbolic matrix dimensions or infinite-dimensional functions, policies, and sets requires higher-order logics such as Isabelle/HOL~\citep{nipkowIsabelleHOLProof2002}, which can express differentiable value functions solving Hamilton-Jacobi-Bellman equations or winning sets in safety games. However, assume-guarantee contracts and runtime monitoring languages typically avoid higher-order and alternating quantifiers to keep verification and monitoring tractable.

\subsection{R2. Temporal Scopes for Signals}

Signal assumptions apply atomic predicates to time-varying signals over specific temporal scopes. Depending on the proof step, a condition on a signal may hold only at initialization, over a finite window, or for all future time.

Of the 146 assumptions on closed-loop signals, 72 specify a temporal scope (49.3\%, or 6.7\% of all 1,072), and 65 of those 72 (90.3\%) impose a magnitude bound or set membership. Most of these 72 assumptions (46, or 63.9\%) constrain signals at initialization ($t = 0$), such as requiring the initial state to lie inside an invariant set~\citep{nadaliTransferSafetyControllers2024,paulsonApproximateClosedLoopRobust2020} or initial tracking errors to start within prescribed bounds~\citep{bergerLearningbasedFunnelMPCOutputconstrained2020}. In 44 of these 46 cases, the assumption applies only at $t = 0$, while the other 2 combine an initial-state bound at $t = 0$ with a disturbance bound over $t \ge 0$~\citep{marchiSafetyStabilityGuarantees2022}.

The 28 assumptions that are not confined to initialization (38.9\%, including those 2 combined cases) span \textit{four temporal scopes}: finite intervals, specific future steps, unbounded horizons, and asymptotic limits. On finite intervals, conditions constrain predicted trajectories over a planning horizon~\citep{duEfficientMotionControl2024,didierAdaptiveModelPredictive2021} or trajectory histories over a past delay window~\citep{schlaginhaufenLearningStableDeep2021}. At specific future steps, conditions apply at a particular step, such as requiring the next state to match a one-step prediction~\citep{zhengHybridPhysicsLearningModel2024}, whereas over unbounded horizons they hold for all \(t \ge 0\)~\citep{huangGuidingVectorField2024,elhakiNeuralNetworkbasedTarget2018}. For asymptotic limits, conditions specify limiting values as \(t \to \infty\), such as estimation errors converging to zero~\citep{shojaeik.AdaptiveNeuralNetwork2021}.

Representing these signal assumptions requires attaching a temporal scope to each signal predicate. Often, proofs constrain the same signal across multiple temporal scopes; for example, one MPC proof depends on three assumptions that bound the same tracking error at initialization, over the prediction horizon, and at the next update step~\citep{bergerLearningbasedFunnelMPCOutputconstrained2020}. Such temporal scoping is well understood in linear temporal logic (LTL)~\citep{pnueliTemporalLogicPrograms1977} and its extensions~\citep{luckcuckFormalSpecificationVerification2019}, such as metric temporal logic (MTL)~\citep{koymansSpecifyingRealTimeProperties1990} and STL~\citep{malerMonitoringTemporalProperties2004,donzeRobustSatisfactionTemporal2010}. These logics already express predicates at the initial time, at discrete steps, and over bounded or unbounded intervals. However, specifying asymptotic limits ($\lim_{t\to\infty} e(t) = 0$) would require either an explicit limit operator or quantification over error thresholds, which is relatively unexplored in temporal specification literature.

\subsection{R3. Stochasticity: Distributions, Statistical Dependence, and Bounds}

Probabilistic assumptions constrain how random quantities are generated and related. These random quantities include process or measurement noise, uncertain model parameters, and datasets. Of the 1,072 assumptions, 29 (2.7\%) state probabilistic conditions across 9 of the 60 publications (15.0\%), which include all 6 publications with stochastic guarantees.

We group these 29 probabilistic assumptions into \textit{three forms}: distribution assignments, statistical independence relations, and expectation or probability bounds. First, distribution assumptions assign a probability law to random quantities, such as Gaussian measurement noise~\citep{fengAdaptiveShieldingParametric2025}, Gaussian process priors~\citep{houLearningDynamicalSystems2025,ostafewRobustConstrainedLearningbased2016}, and Brownian motion in system dynamics~\citep{zhangObserverbasedFinitetimeControl2021}. Second, independence assumptions require random draws to be independent across trials or time steps, such as separate evaluation rollouts~\citep{sunLearningCertifiedControl2021} and stepwise noise independent of prior states~\citep{carmonaMODELFREEMEANFIELDREINFORCEMENT2023}. Third, expectation and probability bounds constrain moments or event probabilities, such as tail probabilities of noise~\citep{fengAdaptiveShieldingParametric2025}, high-probability confidence intervals~\citep{brunkeBarrierBayesianLinear2022}, and exponential moments of uncertainty~\citep{longDistributionallyRobustPolicy2024}.

Expressing these probabilistic assumptions requires constructs for probability distributions, statistical independence, and bounds on probabilities or expectations. Pairing assumptions and guarantees in the same specification may need all three constructs. For example, statistical calibration bounds the marginal probability that the score for a new test trajectory reaches or exceeds a threshold when calibration and test configurations are drawn independently from the same distribution~\citep{sunLearningCertifiedControl2021}. Bounds on trajectory probabilities and expectations can be expressed in probabilistic temporal logics and stochastic contracts, such as probabilistic computation tree logic (PCTL)~\citep{forejtAutomatedVerificationTechniques2011}, probabilistic STL~\citep{sadighSafeControlUncertainty2016}, and stochastic assume-guarantee contracts~\citep{liStochasticContractsCyberphysical2017}. In addition, probability distributions and independent random variables are specified in probabilistic programming languages, such as Stan~\citep{carpenterStanProbabilisticProgramming2017} and Scenic~\citep{fremontScenicLanguageScenario2019}. However, to our knowledge, no CPS specification languages combine probability distributions and statistical independence with probabilistic bounds on trajectories.

\subsection{R4. System Topology and Information Flow}

Many assumptions pertain to information availability --- how information flows across connected components and algorithms. Depending on the system topology, an assumption may state which measurements flow to a controller or which datasets are available to a learning algorithm. Of the 1,072 assumptions, 79 (7.4\%) specify information availability across 37 of the 60 publications (61.7\%). 

Of these 79 assumptions, 75 (94.9\%) specify one of \textit{four input types} for runtime components and offline algorithms: runtime signals (28, 35.4\%), model terms (25, 31.6\%), numerical bounds (15, 19.0\%), or datasets (7, 8.9\%). First, controllers and estimators receive runtime signals as measurements, such as vehicle velocities~\citep{xuRobustAdaptiveDynamic2025,elhakiNeuralNetworkbasedTarget2018} and neighbor outputs~\citep{duEfficientMotionControl2024}. Second, components and algorithms receive known model terms, such as nominal dynamics in feedback control~\citep{somersOnlineAcceleratedDatadriven2024} and candidate certificates in verification~\citep{zhaoNeuralBarrierCertificates2024}. Third, when an underlying quantity is unknown, components or verifiers receive numerical bounds, such as disturbance bounds~\citep{kimImprovingRobustnessReinforcement2019,jabbariaslAdaptiveNeuralNetwork2017} and Lipschitz constants~\citep{nadaliTransferSafetyControllers2024}. Fourth, learning algorithms receive datasets, such as trajectory histories~\citep{obuzAdaptiveControlClass2024} and simulation rollouts~\citep{carmonaMODELFREEMEANFIELDREINFORCEMENT2023}.

Representing these assumptions requires interface constructs that link available inputs to each component or algorithm. These constructs also need to distinguish receiving an exact quantity from receiving only its bound. For example, in time-delayed synchronization, one controller uses an exact time-varying delay \(\tau(t)\) and a second controller uses only an upper bound \(\bar{\tau}\)~\citep{liFinitetimeSynchronizationTimedelayed2018}. Writing only the inequality \(0 \le \tau(t) \le \bar{\tau}\) leaves implicit which exact input each controller receives. Such component interfaces and connections are traditionally represented as annotated component-and-connector graphs in system architecture and modeling languages, such as AADL~\citep{feilerModelBasedEngineeringAADL2012}, SysML~\citep{friedenthalPracticalGuideSysML2014}, Acme~\citep{garlanAcmeArchitecturalDescription2000}, and UML~\citep{rumbaughUnifiedModelingLanguage2004}. In these graphs and in assume-guarantee contracts~\citep{benvenisteContractsSystemDesign2018,incerPactiAssumeGuaranteeContracts2025}, explicit input ports or input variables distinguish a controller that receives \(\tau(t)\) from one that receives \(\bar{\tau}\). For offline design and verification, analysis contracts also specify which model terms and bounds each analysis or synthesis step consumes~\citep{ruchkinContractbasedIntegrationCyberphysical2014,huguesContractsSystemDevelopment2022}. Together, architectural models and analysis contracts already support most of this pattern, although they do not model in detail how datasets are generated from the system or simulator, partitioned, and used in learning and statistical analysis.

%% file: sections/8_discussion.tex
\section{Discussion and Limitations}
\label{sec:discussion}

We first review what our findings imply for assuring data-driven CPS. We then outline four open research challenges and discuss the limitations and threats to validity of our survey.

\subsection{High-Level Reflections}
\label{sec:interpretation}

\emph{Complementarity of data-driven methods and model-based analysis.} Learning from data can reduce the need for an analytical plant model when designing a controller. Establishing a closed-loop guarantee, however, often requires assumptions about the plant dynamics. Of the 174 system guarantees in our corpus, 127 depend directly on plant assumptions, including 107 that require the plant dynamics to have a specified mathematical form (A2).

When learning takes place offline, engineers first use data to train a component or calibrate an uncertainty bound~\citep{brunkeSafeLearningRobotics2022,lindemannFormalVerificationControl2025}. They then establish closed-loop properties using an analytical model together with error bounds or input constraints (G2 and L1). When parameters are updated online, the Lyapunov proofs discussed in L1 and L2 analyze the parameter updates and plant dynamics together.

\emph{Assume-proxy-guarantee pattern.} In contract-based design, engineers verify each component against an interface contract~\citep{benvenisteContractsSystemDesign2018}. Any implementation satisfying that contract preserves the corresponding system guarantee. In our corpus, closed-loop proofs involving learned components sometimes follow a different approach. As illustrated in G1, the proof analyzes an idealized proxy, such as an optimal policy, a nominal controller, or ideal weights, and establishes a closed-loop guarantee under assumptions that link the learned component to that proxy. We refer to this as the \emph{assume-proxy-guarantee} pattern.

Of the 27 system guarantees that build on an earlier guarantee for a learned component, 15 also depend on direct assumptions about the same or another learned component (L1). Engineers can sometimes establish error bounds through offline verification or enforce input constraints at runtime through projection or safety filters. An assurance gap remains when properties assumed by the proof, such as uniform approximation bounds, stabilizing weights, or zero certificate training loss, are neither established through training nor verified separately or enforced at runtime. After retraining, properties that depend on the learned weights must be established again.

\emph{Which assumptions to validate?} A theorem statement alone may not tell engineers which assumptions require validation before deployment. As discussed in A1, some assumptions hold \emph{by construction}, while others impose \emph{applicability conditions}. For example, engineers can choose a positive-definite gain matrix when designing a controller. Choosing a feedback gain that exceeds an approximation-error bound, however, requires information about that error.

In modular proofs, a theorem with few direct assumptions may depend on applicability conditions stated only in earlier lemmas (Figure~\ref{fig:link-structures}a). To determine which assumptions require validation, engineers need to trace these dependencies and distinguish conditions satisfied by design from those that depend on the system or its operating environment.

\subsection{Open Research Challenges}
\label{sec:research-directions}

Our findings suggest four open research challenges for assuring data-driven CPS (OC1--OC4). Table~\ref{tab:open-challenges} summarizes each challenge with the motivating survey findings.

\begin{table}[!hbp]
\caption{Open research challenges (OC1--OC4) for assuring data-driven CPS.}
\label{tab:open-challenges}
\footnotesize
\setlength{\tabcolsep}{4pt}
\renewcommand{\arraystretch}{1.08}
\begin{tabularx}{\linewidth}{@{}l >{\hsize=0.66\hsize\linewidth=\hsize\raggedright\arraybackslash}X >{\hsize=1.34\hsize\linewidth=\hsize\raggedright\arraybackslash}X@{}}
\toprule
\textbf{ID} & \textbf{Open Challenge} & \textbf{Motivating Findings} \\
\midrule
\textbf{OC1} & Composing statistical bounds across closed-loop trajectories & Most guarantees are deterministic (335 of 356, 94.1\%). Of the 17 stochastic guarantees with probability bounds derived from data, only 6 (in 2 publications) apply to the closed-loop system, versus 11 for components, certificates, or predictions (G2, Figure~\ref{fig:certainty-tree}). \\
\addlinespace[2pt]
\textbf{OC2} & Establishing the component properties assumed by closed-loop proofs & Of the 79 guarantees that depend on properties of learned components, 63 (79.7\%) rely on direct assumptions about those properties. These include 17 of the 33 that build on an earlier guarantee for a learned component (L1). \\
\addlinespace[2pt]
\textbf{OC3} & Monitoring assumptions at runtime and recovering from violations & Some assumptions constrain unknown dynamics or future trajectories and cannot be monitored from measurements alone (A1 and A3). In addition, 252 of the 1,072 assumptions (23.5\%) are shared across properties (L3). \\
\addlinespace[2pt]
\textbf{OC4} & Combining assumption specifications for verification, synthesis, and monitoring & Of the 1,072 assumptions, 213 (19.9\%) require quantifiers, temporal scopes, stochasticity, or input interfaces beyond atomic predicates and Boolean connectives (R1--R4, Table~\ref{tab:representation-requirements}). \\
\bottomrule
\end{tabularx}
\end{table}

\emph{OC1. Composing statistical bounds across closed-loop trajectories.} Statistical methods such as probably approximately correct (PAC) learning~\citep{kearnsIntroductionComputationalLearning1994} and conformal prediction~\citep{lindemannFormalVerificationControl2025} provide error bounds from finite data under assumptions of independence or exchangeability. In a closed-loop system, however, each control input affects subsequent states, so states along a trajectory need not be exchangeable. Changes in the control policy can also shift the state distribution away from that of the offline data.

These difficulties help explain why statistical bounds on individual components or predictions do not readily extend to closed-loop trajectories. Examples in G2 include Q-learning error bounds~\citep{carmonaMODELFREEMEANFIELDREINFORCEMENT2023}, Gaussian process prediction intervals~\citep{ostafewRobustConstrainedLearningbased2016}, and performance bounds on a single test trajectory under a fixed policy~\citep{sunLearningCertifiedControl2021}. Only six data-driven stochastic guarantees in our corpus apply to the closed-loop system (Table~\ref{tab:open-challenges}). In two of them, a runtime shield allocates a risk budget across inference updates within each episode. With a fixed risk budget per episode, the union bound on the probability of failure grows linearly with the number of episodes~\citep{fengAdaptiveShieldingParametric2025}. The other four use a Lyapunov argument over a confidence set of probability distributions, with an uncertain parameter held fixed along each trajectory. For the learned policy, the analysis additionally requires bounded spacing between state samples and zero training loss~\citep{longDistributionallyRobustPolicy2024}.

Recent work beyond our corpus addresses distribution shifts in conformal prediction. Existing methods provide finite-horizon bounds under a fixed policy~\citep{lindemannConformalPredictionSTL2023} or a known bound on distribution shift~\citep{zhaoRobustConformalPrediction2024}, or establish time-averaged coverage~\citep{dixitAdaptiveConformalPrediction2022}. Another method adjusts conformal bounds for distribution shifts induced by iterative policy updates, but its analysis is limited to episodic, finite-horizon open-loop planning with known sensitivity constants~\citep{mirzaeedodangehSafePlanningInteractive2026}. For closed-loop systems, an open challenge is to bound the distribution shift induced by changes in feedback policies. Establishing guarantees over multiple steps or unbounded horizons also requires combining statistical bounds with Lyapunov, barrier, or reachability analyses or with stochastic abstraction methods.

\emph{OC2. Establishing the component properties assumed by closed-loop proofs.} Offline training optimizes the weights of a learned component to reduce empirical loss on finite data. In contrast, closed-loop proofs require properties that loss minimization does not guarantee, whether on the training set or over a continuous operating domain. In our corpus, controllers can satisfy some of these requirements through output projection~\citep{paulsonApproximateClosedLoopRobust2020}, output clipping~\citep{kargStabilityFeasibilityNeural2020}, or differentiable barrier layers~\citep{xiaoABNetAdaptiveExplicitBarrier2025}, while verification methods check learned components over bounded domains using state-space grids~\citep{sunLearningCertifiedControl2021} or interval reachability~\citep{jafarpourIntervalReachabilityNonlinear2023}. However, projection, clipping, and barrier layers enforce only pointwise convex constraints on control inputs, whereas state-space grids and interval reachability scale poorly beyond low-dimensional state spaces and feedforward networks.

When these methods do not apply, closed-loop proofs assume the required properties of the learned component. Examples include zero certificate loss on the training set~\citep{longDistributionallyRobustPolicy2024,schlaginhaufenLearningStableDeep2021}, asymptotic stability of a nominal learned policy~\citep{kimImprovingRobustnessReinforcement2019}, and stabilizability of a learned recurrent predictor's linearization~\citep{xiaoBuildingThermalModeling2023}. An open question is how to incorporate formal verification into training so that the learned component satisfies the properties assumed by the closed-loop proof. Verifying certificate inequalities, policy stability, and model stabilizability also remains challenging for higher-dimensional systems and recurrent neural networks.

\emph{OC3. Monitoring assumptions at runtime and recovering from violations.} Even when a guarantee is established before deployment, its assumptions on plant dynamics, disturbances, and trajectories can be violated at runtime. Runtime monitors can detect such violations by checking state transitions on observed signals~\citep{mitschModelPlexVerifiedRuntime2016}, inferring unmeasured or future states from an assumed system model~\citep{cimattiAssumptionBasedRuntimeVerification2019}, or composing probabilities from assumption monitors calibrated on labeled data~\citep{ruchkinConfidenceCompositionMonitors2022}. When an assumption specific to a learned primary controller fails (e.g., states leave the training domain), Simplex architectures can switch to a verified backup controller~\citep{wangRSimplexRobustControl2018,ashmoreAssuringMachineLearning2021}. However, our findings point to \textit{two obstacles} for assumption monitoring and backup control.

First, some assumptions constrain unknown plant terms or signals over future horizons, so measurements alone may be insufficient to determine whether these assumptions hold. Examples discussed in A1 and A3 include bounds on approximation error for unknown plant dynamics~\citep{jabbariaslAdaptiveNeuralNetwork2017} and persistent excitation over all future steps~\citep{somersOnlineAcceleratedDatadriven2024}.

Second, guarantees for different properties often share assumptions about plant dynamics, disturbances, and operating conditions (L3). The guarantees for a primary controller and its backup may also depend on the same assumption, such as a bound on a disturbance. If the disturbance exceeds that bound, neither guarantee applies.

When system models or labeled data are unavailable, an open challenge is to estimate confidence that assumptions about unknown dynamics and future trajectories hold. For backup control, the challenge is to establish guarantees under weaker assumptions so that a violation affecting the primary controller need not invalidate the backup controller's guarantee.

\emph{OC4. Combining assumption specifications for verification, synthesis, and monitoring.} A single closed-loop proof can involve several representation patterns from Table~\ref{tab:representation-requirements}. For example, adaptive shielding requires the existence of a control input for each state ($\forall\exists$), bounds on initial states, a specified distribution for measurement noise, and restrictions on the observations available to each component~\citep{fengAdaptiveShieldingParametric2025}. Some analyses assume that controller synthesis terminates and impose conditions on initial sets and simulated datasets~\citep{nadaliTransferSafetyControllers2024}. Others assume that noise sequences are independent and specify which trajectory datasets are available to learning algorithms~\citep{carmonaMODELFREEMEANFIELDREINFORCEMENT2023}.

As discussed in Section~\ref{sec:representation}, most specification languages support only some of these patterns. The Integration Property Language (IPL), for example, connects component architectures with behavioral models and quantified formulas~\citep{ruchkinIPLIntegrationProperty2018,luckcuckFormalSpecificationVerification2019}, but does not directly express probability distributions, statistical independence, or dataset inputs to learning algorithms. All four patterns can be formalized in higher-order logic using Isabelle/HOL, although verification may require interactive proof~\citep{nipkowIsabelleHOLProof2002}.

The extent to which verification, synthesis, and monitoring can be automated depends in part on the form of the specification. Pacti uses polyhedral constraints for contracts~\citep{incerPactiAssumeGuaranteeContracts2025}, some assumption synthesis methods use finite-state abstractions~\citep{anandComputingAdequatelyPermissive2023,pasareanuAssumptionGenerationLearningEnabled2023}, and ModelPlex uses quantifier elimination in first-order real arithmetic for monitor synthesis~\citep{mitschModelPlexVerifiedRuntime2016}. An open question is which combinations of the four representation patterns a single specification language can support while keeping automated assume-guarantee reasoning, assumption synthesis, and runtime monitoring computationally tractable.

\subsection{Limitations and Threats to Validity}
\label{sec:limitations}

\emph{Corpus selection and sample size.} The distributions of guarantees and assumptions in our corpus of 60 publications may not generalize to the broader literature on data-driven CPS. Under the eligibility criteria defined in Section~\ref{sec:population}, each publication must establish a rigorous guarantee for the closed-loop system or prove that its result implies one. Consequently, empirical testing and falsification~\citep{vin3DEnvironmentModeling2023} fall outside our scope, and most included publications use model-based control and formal verification. Our Scopus search query may also miss eligible publications that use different terminology, such as those in interactive theorem proving~\citep{fultonKeYmaeraAxiomaticTactical2015,luckcuckFormalSpecificationVerification2019}.

Publications contribute different numbers of guarantees and assumptions to our corpus. Weighting each publication equally changes the proportion of deterministic guarantees only slightly, from 94.1\% to 95.1\%. Percentages in smaller subgroups are more sensitive to individual publications. In G1, 18 of the 34 guarantees for learned components (52.9\%) maintain the same property as their idealized counterparts under added conditions. Three publications contribute 10 of these 18 guarantees~\citep{kargStabilityFeasibilityNeural2020,brunkeBarrierBayesianLinear2022,paulsonApproximateClosedLoopRobust2020}. In A1, 316 of the 611 assumptions on designed objects (51.7\%) hold by construction. These percentages are close to 50\%, so we cannot conclude whether either proportion exceeds 50\% in the broader literature.

\emph{Implicit assumptions and category definitions.} Our extraction method (Section~\ref{sec:data-extraction}) may miss assumptions that authors leave implicit, such as exact state measurements or exact arithmetic. Even within the same corpus, percentages depend on how we define categories. In L3, we counted an assumption as shared across properties if two guarantees in the same publication depended on it directly and each established at least one property that the other did not. Under this definition, 23.5\% of assumptions were shared. When we relaxed the latter condition to require only that the two sets of properties differ, this proportion increased to 29.0\%.

\emph{Coding consistency.} Agreement between the two raters was lowest for the object of a guarantee ($\kappa = 0.59$, Table~\ref{tab:coding-consistency}), particularly for the category \emph{system or component} ($\kappa = 0.28$). One recurring difficulty was deciding whether to classify the system itself as an object of the guarantee when a theorem expressed a system property in terms of state trajectories or tracking errors. These disagreements affect only the object counts in Table~\ref{tab:guarantee-taxonomy}, since our analyses in Sections~\ref{sec:guarantees}--\ref{sec:representation} do not group guarantees by object.

\begin{table}[tbp]
\caption{Inter-rater agreement across the six taxonomy dimensions on 12 randomly sampled publications (74 guarantees and 209 assumptions). Both raters classified all 74 guarantees as deterministic. Since observed and expected agreement were both 100\%, $\kappa$ and its confidence interval are undefined (N/A). The 95\% confidence intervals (CIs) come from 2,000 paper-level bootstrap resamples.}
\label{tab:coding-consistency}
\footnotesize
\setlength{\tabcolsep}{5pt}
\renewcommand{\arraystretch}{1.08}
\begin{tabular}{@{}llrrrr@{}}
\toprule
\textbf{Unit ($n$)} & \textbf{Dimension} & \textbf{Agreement (\%)} & \textbf{Exact-Set Match (\%)} & \textbf{Cohen's $\kappa$} & \textbf{95\% CI} \\
\midrule
Guarantee (74) & Property & 97.5 & 83.8 & 0.91 & 0.84--0.96 \\
 & Temporal pattern & 93.9 & 82.4 & 0.85 & 0.74--0.92 \\
 & Object & 85.1 & 66.2 & 0.59 & 0.47--0.72 \\
 & Certainty & 100.0 & 100.0 & N/A & N/A \\
\midrule
Assumption (209) & Kind of condition & 96.1 & 77.0 & 0.81 & 0.76--0.86 \\
 & Object & 96.8 & 73.2 & 0.79 & 0.74--0.83 \\
\bottomrule
\end{tabular}
\end{table}

\emph{Scope of evaluation.} We analyzed the assumptions used in published proofs without independently checking their derivations (Section~\ref{sec:guarantee-definition}). Since these proofs establish sufficient conditions for a property to hold in a mathematical model, a deployed system may still satisfy that property when an assumption is violated. In Section~\ref{sec:representation}, we compared how selected specification and architecture languages support the four representation patterns without encoding all 1,072 assumptions in those languages. The practical usefulness of our recommendations for validating assumptions (Section~\ref{sec:interpretation}) remains to be evaluated with engineers.

%% file: sections/9_conclusion.tex
\section{Conclusion}
\label{sec:conclusion}

In this survey, we analyzed how guarantees for data-driven CPS depend on assumptions. We randomly ordered 3,382 unique Scopus records (2016–2025) and selected the first 60 eligible publications, from which we extracted 356 guarantees, 369 supports, 1,072 assumptions, and 1,898 links between assumptions and supports. Overall, nearly all surveyed guarantees are deterministic: when approximation error arises, proofs bound that error, constrain control inputs, or establish weaker or different properties. These guarantees require assumptions on learned components, plant dynamics, environments, and data. In formal specifications, most assumptions can be expressed with equations, inequalities, set membership, and properties such as Lipschitz continuity, while the rest require additional constructs that few specification languages provide in a unified way.

Our findings point to three lessons for assuring data-driven CPS. First, data-driven methods and model-based analysis appear complementary. Engineers use data to train components or calibrate uncertainty bounds and then prove closed-loop properties using analytical plant models. Second, for systems with learned components, assurance can shift away from traditional contract-based design. In the assume-proxy-guarantee pattern, proofs analyze an idealized proxy and assume conditions that link the learned component to that proxy. When training alone does not establish those conditions, engineers may need to verify them offline or enforce input constraints at runtime. After retraining, properties that depend on the learned weights must be established again. Third, validation for deployment cannot be planned from the assumptions in a theorem statement alone. Engineers must also trace assumptions through earlier lemmas, separating what holds by construction from applicability conditions on the system, its environment, and data collection.

This survey's findings motivate four open challenges. First, proving stochastic guarantees for closed-loop trajectories can require bounding distribution shift and composing statistical bounds with Lyapunov, barrier, or reachability analyses over multiple time steps. Second, establishing the properties of learned components assumed by closed-loop proofs may require incorporating formal verification into training and extending existing verification methods to higher-dimensional state spaces and recurrent neural networks. Third, runtime assurance calls for monitors that estimate confidence in assumptions on unknown dynamics or future trajectories, together with backup controllers whose guarantees depend on weaker or independent assumptions. Finally, specification languages should support combinations of the four representation patterns while keeping automated verification, assumption synthesis, and runtime monitoring tractable.